\documentclass[a4paper,UKenglish,cleveref, autoref, thm-restate]{lipics-v2021}

\hideLIPIcs  

\title{Monitorability in Multiplayer Partially Observable Stochastic Games} 

\author{Krishnendu Chatterjee}
{Institute of Science and Technology Austria (ISTA), Klosterneuburg, Austria}
{krishnendu.chatterjee@ist.ac.at}
{https://orcid.org/0000-0002-4561-241X}
{}

\author{David Lurie}
{Institute of Science and Technology Austria (ISTA), Klosterneuburg, Austria}
{david.lurie@ist.ac.at}
{https://orcid.org/0009-0005-3903-6136}
{}

\author{Raimundo Saona}
{Department of Mathematics, London School of Economics and Political Science, London, United Kingdom}
{raimundo.saona@gmail.com}
{https://orcid.org/0000-0001-5103-038X}
{}

\authorrunning{K. Chatterjee, D. Lurie, and R. Saona}

\Copyright{Krishnendu Chatterjee, David Lurie, and Raimundo Saona}

\funding{
This work was supported by the ANRT under the French CIFRE Ph.D. program in collaboration between NyxAir and Paris-Dauphine University (Contract CIFRE No. 2022/0513),
by the French Agence Nationale de la Recherche (ANR) under reference ANR-21-CE40-0020 (CONVERGENCE project),
and partially supported by the Austrian Science Fund (FWF), grant 10.55776/COE12,
the ERC Consolidator Grant 863818 (ForM-SMArt),
and the Chilean National Agency for Research and Development (ANID Chile), grant ACT210005.
Part of this work was done at NyxAir (France) by David Lurie.
}



\category{} 

\relatedversion{} 

\nolinenumbers 

\EventEditors{John Q. Open and Joan R. Access}
\EventNoEds{2}
\EventLongTitle{42nd Conference on Very Important Topics (CVIT 2016)}
\EventShortTitle{CVIT 2016}
\EventAcronym{CVIT}
\EventYear{2016}
\EventDate{December 24--27, 2016}
\EventLocation{Little Whinging, United Kingdom}
\EventLogo{}
\SeriesVolume{42}
\ArticleNo{23}

\usepackage{mathtools}                 
\usepackage{bbold}                    
\usepackage{float}                 
\usepackage{booktabs}                
\usepackage{tikz}
\usetikzlibrary{positioning, arrows}   

\newcommand{\A}{\mathcal{A}}
\renewcommand{\H}{\mathcal{H}}

\newcommand{\C}{\mathcal{C}}

\newcommand{\I}{\mathcal{I}}

\newcommand{\M}{\mathcal{M}}
\newcommand{\K}{\mathcal{K}}

\renewcommand{\P}{\mathcal{P}}

\renewcommand{\S}{\mathcal{S}}

\newcommand{\X}{\mathcal{X}}

\newcommand{\NN}{\mathbb{N}}
\newcommand{\PP}{\mathbb{P}}

\newcommand{\RR}{\mathbb{R}}

\newcommand{\supp}{\textnormal{supp}}   

\newcommand{\Left}{\texttt{Left}}
\newcommand{\Right}{\texttt{Right}}
\newcommand{\Down}{\texttt{Down}}
\newcommand{\Commit}{\texttt{Commit}}
\newcommand{\Restart}{\texttt{Restart}}
\newcommand{\Approach}{\texttt{Approach}}
\newcommand{\eps}{\varepsilon}
\newcommand{\suffix}{\textnormal{suffix}}
\newcommand{\until}{\,..\,}
\newcommand{\given}{\,|\,}
\newcommand{\givenm}{\,\middle|\,}

\allowdisplaybreaks[4]

\begin{document}

\maketitle

\begin{abstract}
    Formal analysis studies whether mathematical models of systems satisfy desired properties.
    A classic approach to checking these properties is \emph{static analysis}, which reasons about all possible executions of a model.
    While it can provide strong guarantees, it is often undecidable or computationally intractable.
    This motivates \emph{dynamic analysis} as a more practical alternative, since it reasons only about the execution observed at runtime.
    We present a systematic study of dynamic analysis for multiplayer partially observable stochastic games (MPOSGs), a general mathematical framework for modeling the interaction of multiple players with partial information about the environment.
    We introduce two central notions: 
    (1)~\emph{monitorability}, which asks whether the belief dynamics can be approximately tracked by a finite-state monitor; 
    and (2)~\emph{robust monitorability}, which additionally requires a single monitor to track the belief under small perturbations of the transition probabilities.
    First, we establish that blind Markov chains are monitorable but not robustly monitorable in general.
    Second, we show that adding either a player (yielding a blind MDP) or signals (yielding a partially observable Markov chain) breaks monitorability in general.
    Third, we introduce two structural conditions: \emph{approximate bounded reachability}, under which the belief is approximately determined by a bounded suffix of the history, and \emph{probabilistic approximate bounded reachability}, its probabilistic relaxation.
    We show that the former guarantees monitorability but not robust monitorability in general, whereas the latter guarantees neither.
    Finally, we identify two well-known conditions from the literature, \emph{ergodicity} and \emph{primitivity}, and prove that both imply approximate bounded reachability and ensure robust monitorability.
\end{abstract}

\section{Introduction}

\paragraph*{Static analysis and dynamic analysis}
    Formal analysis studies whether a mathematical model satisfies a specification, that is, a property that the underlying system is expected to exhibit.
    Two main approaches are commonly used to this end: \emph{static analysis} and \emph{dynamic analysis}.
    Static analysis checks whether a model satisfies the specification by reasoning about all possible executions, without running the system.
    Classic examples include model checking~\cite{clarke1999modelchecking} and Hoare-style program analysis~\cite{hoare1969axiomatic}.
    While static analysis offers strong guarantees, it is often computationally intractable.
    This difficulty comes both from the intrinsic complexity of the verification problems and from the size of the systems being analyzed~\cite{baier2008principles,nielson2004principles}.
    By contrast, dynamic analysis reasons about a single execution that is actually observed rather than all possible executions, while running the system.
    It is therefore lightweight and computationally efficient, but still provides useful information about the system.
    Standard examples include runtime verification~\cite{leucker2009brief} and monitoring of temporal properties~\cite{havelund2001monitoring}.
    In automata-theoretic terms, static analysis problems such as model checking naturally correspond to language inclusion, whereas dynamic analysis is conceptually similar to the simpler membership problem~\cite{gosain2015survey,leucker2009brief}.

\paragraph*{Model description}
    We study dynamic analysis for \emph{multiplayer partially observable stochastic games} (MPOSGs), a general mathematical framework for modeling the interaction of finitely many players who have partial information about the environment.
    The game starts from a common initial belief, i.e., a probability distribution over the environment states.
    At each stage, all players choose an action simultaneously.
    The current state and the chosen actions determine a probability distribution over the next state and the public signal.
    The players observe the actions and the signal, but not the hidden state itself.
    Consequently, as the game evolves, all players maintain a common belief over the current state.
    MPOSGs subsume several well-known standard stochastic models:
    \begin{itemize}
        \item 
            \emph{Full information:} the signal corresponds to the state. 
            This includes \emph{stochastic games}~\cite{shapley1953stochastic}, \emph{Markov decision processes} (MDPs)~\cite{bellman1957markovian, howard1960DynamicProgrammingMarkov}, and \emph{Markov chains}~\cite{norris1998markov}.

        \item 
            \emph{Blind information:} the signal is uninformative.
            This includes \emph{multiplayer blind stochastic games} (MBSGs), \emph{blind stochastic games}~\cite{venel2015commutative}, \emph{blind MDPs}~\cite{paz1971introduction,rabin1963probabilistic}, and \emph{blind Markov chains}.

        \item
            \emph{Partial information:} the signal provides partial information about the state.
            This includes \emph{partially observable stochastic games} (POSGs)~\cite{solan2016stochastic}, \emph{partially observable Markov decision processes} (POMDPs)~\cite{astromOptimalControlMarkov1965}, and \emph{partially observable Markov chains} (POMCs), also known as \emph{hidden Markov chains}.
    \end{itemize}   
    These models have a wide range of applications. 
    In the single-player setting, POMDPs have been used in computational biology~\cite{durbin1998BiologicalSequenceAnalysis}, reinforcement learning~\cite{kaelbling1996reinforcement}, probabilistic specification languages~\cite{baier2012probabilistic}, and decision-making with uncertainty~\cite{cassandra1998survey}.
    In the two-player setting, stochastic games are a central model in reactive synthesis~\cite{chatterjee-henzinger-2012}.
    In the multiplayer setting, MPOSGs provide the standard framework for reasoning about multi-agent decision-making~\cite{bowling2000analysis}.
    
\paragraph*{Limits of static analysis and motivation for dynamic analysis}
    Many static analysis problems for MPOSGs are computationally intractable, even for simple subclasses:
    \begin{itemize}
        \item
            \emph{Partial information.}
            For POMDPs, basic problems are undecidable, e.g., quantitative analysis for reachability objectives and almost-sure analysis for co-B\"uchi objectives~\cite{madani2003undecidability,baier2012probabilistic,chatterjee2016decidable}.
            Those that are decidable have high computational complexity, e.g., almost-sure reachability is PSPACE-complete for blind MDPs and EXPTIME-complete for POMDPs~\cite{papadimitriou1987complexity,baier2012probabilistic,chatterjee2013survey}.

        \item
            \emph{Multiple players.}
            For multiplayer stochastic games, basic questions about equilibria are undecidable for reachability objectives~\cite{ummels2011complexity}.
            Even the existence of equilibria remains open for simple subclasses such as quitting games~\cite{solan2001quitting}.

    \end{itemize}
    Given these limitations of static analysis, dynamic analysis is an attractive alternative for the formal analysis of MPOSGs.

\paragraph*{Prior work on dynamic analysis}
    Dynamic analysis has previously been studied for subclasses of MPOSGs and for particular specifications, e.g., monitoring reachability properties for MDPs~\cite{junges2021runtime} and monitoring algorithmic fairness in the context of AI applications~\cite{henzinger2023run,baumeister2025stream}.
    Henzinger and Saraç~\cite{henzinger2020monitorability} studied how assumptions on admissible traces affect the monitorability of trace properties.
    Dynamic analysis has been developed for monitoring risk in POMDPs~\cite{junges2021runtime}, properties of general traces under assumptions~\cite{henzinger2020monitorability} (including qualitative analysis of stochastic systems), and quantitative safety and liveness through finite monitors~\cite{henzinger2023quantitative}.
    For surveys on dynamic analysis, we refer the reader to Sánchez et al.~\cite{sanchez2019survey}, Taleb et al.~\cite{taleb2023uncertainty}, and Gosain and Sharma~\cite{gosain2015survey}.
    However, to the best of our knowledge, no systematic study of dynamic analysis for MPOSGs has been conducted.
    The goal of the present work is to provide such a study.

\paragraph*{Belief monitoring}
    The classical approach to monitoring focuses on specific properties, such as safety, reachability, or liveness objectives~\cite{henzinger2020monitorability,boker2025safety,henzinger2023quantitative}.
    In contrast, we take an objective-independent perspective centered on the most fundamental object in the analysis of MPOSGs: the \emph{belief}.
    A belief is a probability distribution over the states of the environment given the history of actions and signals.
    This naturally leads to the question of whether the evolution of beliefs can itself be tracked by a finite-state device, called a \emph{monitor}.
    A monitor is a finite-state machine that takes the actions played and the signals observed as input and produces a belief as output.
    We formalize this question through two new notions:
    (1)~\emph{monitorability}, which asks whether the belief dynamics can be approximated by a finite-state monitor (\Cref{Definition: Monitorability});
    and (2)~\emph{robust monitorability}, which additionally requires that a single monitor remains effective even under small perturbations of the transitions (\Cref{Definition: Robust monitorability}).

\paragraph*{Motivation for belief monitoring}
    The belief is a sufficient statistic for decision-making under partial information~\cite{astromOptimalControlMarkov1965}.
    Therefore, a model with partial information can be represented as a model with full information whose states are beliefs.
    Because monitoring is already well understood for systems with full information~\cite{leucker2009brief,bauer2011runtime}, belief monitoring provides an objective-independent and black-box method for systems with partial information.
    Indeed, once the belief is tracked, existing methods for the full-information setting can be applied directly.
    Although our approach is objective-independent, we illustrate in the paragraph \emph{\nameref{Paragraph: Novelty and significance}} how it benefits several important classes of objectives.

\paragraph*{Main results}
    Because monitoring Markov chains is straightforward, we consider scenarios involving partial information and multiple players.
    Our results are organized around two notions, monitorability and robust monitorability.
    \begin{itemize}
        \item
            \emph{Monitorability} (\Cref{Subsection: Monitorability}).
            Blind Markov chains are monitorable, but introducing either a single player with three actions (i.e., a blind MDP) or partial observability with three signals (i.e., a POMC) breaks monitorability.
            Therefore, MPOSGs are not monitorable in general (\Cref{Theorem: Negative Results on Monitorability}).
            We introduce \emph{approximate bounded reachability} (ABR) (\Cref{Definition: Bounded reachable MPOSG}) and show that it implies monitorability (\Cref{Theorem: Positive Results on Monitorability}).
            However, we show that its probabilistic relaxation, called \emph{probabilistic ABR} (\Cref{Definition: probabilistic bounded reachable MPOSG}), does not imply monitorability (\Cref{Theorem: Probabilistic Approximate Bounded Reachability is not Monitorable}).
            
        \item
            \emph{Robust monitorability} (\Cref{Subsection: Model Misspecification}).
            ABR does not imply robust monitorability, already for blind Markov chains (\Cref{Theorem: Approximate Bounded Reachability is not Robustly Monitorable}).
            We introduce two subclasses based on conditions that have been extensively studied for more than five decades~\cite{cohen1982sets,seneta2006non}, namely \emph{ergodic MBSGs} (\Cref{Definition: Ergodic blind stochastic games}) and \emph{primitive MPOSGs} (\Cref{Definition: hidden stochastic game primitive}).
            Both have ABR and are robustly monitorable (\Cref{Theorem: Ergodic implies ABR and robust monitorability} and \Cref{Theorem: Primitive implies ABR and robust monitorability}).
            Finally, deciding whether an MPOSG (resp., an MBSG) is primitive (resp., ergodic) is in PSPACE (\Cref{Theorem: Verifying Primitive and Ergodic is PSPACE}).
    \end{itemize}
    \noindent We summarize these results in \Cref{Table: A} and \Cref{Table: B}.
    ``Yes'' means that every model in the class satisfies the property, whereas ``No'' means the property fails in general.

\begin{table}[H]
    \caption{Monitorability results for MPOSGs.}
    \label{Table: A}

    \centering
    \setlength{\tabcolsep}{8pt}
    \renewcommand{\arraystretch}{1.2}
    \begin{tabular}{@{\quad}lcc@{\quad}}
        \toprule
        \textsc{Model} & \textsc{Monitorable} & \textsc{Robustly Monitorable} \\
        \midrule
        Blind Markov chain & Yes & No \\
        POMC & No  & No \\
        Blind MDP & No  & No \\
        MPOSG & No & No \\
        \bottomrule
    \end{tabular}
\end{table}

\begin{table}[H]
    \caption{Monitorability results for subclasses of MPOSGs.}
    \label{Table: B}

    \centering
    \setlength{\tabcolsep}{8pt}
    \renewcommand{\arraystretch}{1.2}
    \begin{tabular}{@{\quad}lcc@{\quad}}
        \toprule
        \textsc{Model} & \textsc{Monitorable} & \textsc{Robustly Monitorable} \\
        \midrule
        MPOSG with probabilistic ABR & No & No \\
        MPOSG with ABR & Yes & No \\
        Ergodic MBSG   & Yes  & Yes \\
        Primitive MPOSG & Yes  & Yes \\
        \bottomrule
    \end{tabular}

\end{table}

\paragraph*{Technical contributions}
    This paper makes the following technical contributions.
    First, in the basic setting of blind Markov chains, we use the standard decomposition of a Markov chain into transient states and closed communicating classes to show that long histories essentially identify the belief.
    Next, when considering actions or signals, we exploit a finite-memory cycling argument to build counterexamples to monitorability. 
    In particular, we show that actions and signals introduce the same complications via a marginalization argument.
    Therefore, monitorability requires structural properties of the belief dynamics: an observable summary with finitely many possibilities that is easy to keep track of.
    Because the history is the only observable, and a monitor can keep track of a long but finite suffix, we introduce a general condition called \emph{approximate bounded reachability} (\Cref{Definition: Bounded reachable MPOSG}) that provides a quantitative finite-recall principle over the infinite space of beliefs.
    While the construction of a monitor is relatively straightforward, we show that this condition does not provide robust monitorability by constructing an explicit blind Markov chain example that satisfies approximate bounded reachability and is not robustly monitorable. 
    We then introduce a weaker condition, \emph{probabilistic approximate bounded reachability} (\Cref{Definition: probabilistic bounded reachable MPOSG}), and show that it does not imply monitorability.
    Finally, we make a strong connection with mixing theory for products of nonnegative matrices including \emph{ergodicity} and \emph{primitivity}, which have been extensively studied in the literature~\cite{cohen1982sets,seneta2006non,wolfowitz1963products}.
    These conditions imply a ``contraction'' property on the belief dynamics, meaning that the influence of the distant past on the belief dynamics vanishes over time.
    We show that these properties imply approximate bounded reachability, so they form a subclass, and more importantly make the belief dynamics stable under small perturbations of the transition matrices.
    Consequently, our monitor construction can approximately track the beliefs even under small perturbations of the model, which provides robust monitorability.

\paragraph*{Novelty and significance}\label{Paragraph: Novelty and significance}
    This work has two distinguishing features that, to the best of our knowledge, have not yet been considered in the literature. 
    First, we study dynamic analysis in the general setting of MPOSGs, which combines multiplayer interaction with partial information.
    Second, we develop an objective-independent framework for dynamic analysis by monitoring the belief, the central object for reasoning under partial information. 
    We already discussed the motivation for belief-monitoring above, and below we present specific objectives that directly benefit from belief-monitoring: 
    \begin{itemize}
        \item    
            For \emph{reachability objectives}, if the goal is to reach a set of target observations, then tracking observations is sufficient. 
            If the goal is instead to reach a set of target states, then the belief directly gives the probability that the current state belongs to the target set, by summing the belief mass over the target states.

        \item   
            For \emph{belief-reachability objectives}~\cite{asadi2026revealing}, which generalize standard reachability objectives, the goal is to reach a designated set of beliefs. 
            In this case, monitoring the belief can be used to check whether the current belief belongs to the desired set.
            The significance of belief-reachability is that there are scenarios in which, once a target belief is reached, certain tasks can be achieved with a desired probability \cite{asadi2026revealing}. 
            The same reasoning also applies to safety and belief-safety objectives.

        \item  
            For \emph{stage-reward objectives}, which are common in reinforcement learning, each state-action pair is associated with a reward. 
            Given the current belief, one can compute the expected one-step reward, and hence the total or average reward along the observed run can be obtained.

    \end{itemize}


\section{Preliminaries}\label{Section: Preliminaries}

This section introduces \emph{multiplayer partially observable stochastic games} (MPOSGs) and relevant tools.

\paragraph*{Notation}
    We denote sets using calligraphic letters (e.g., $\A$, $\H$, $\K$, $\S$), their elements using lowercase letters (e.g., $a$, $h$, $k$, $s$), and random elements and matrices with uppercase (e.g., $A$, $H$, $K$, $S$). 
    The notation $[a \until b]$, where $a$ and $b$ are integers, represents the set $\{a,\allowbreak a+1,\allowbreak \ldots,\allowbreak b\}$.
    The set of real numbers is denoted by $\RR$, while $\NN$ and $\NN^*$ represent the sets of natural numbers and nonzero natural numbers, respectively.
    Consider a finite set $\C$.
    Let $\Delta(\C)$ be the set of probability distributions over $\C$. 
    Given $v \in \RR^{\C}$, denote the $L^1$-norm by $\| v \|_1 \coloneqq \sum_{x\in \C} \left| v(x)\right|$.
    Given $Q \in \RR^{\C \times \C}$, denote the $L^\infty$-norm by $\| Q \|_\infty \coloneqq \max_{x, y \in \C} \left| Q_{x, y} \right|$.

\begin{definition}
    A \emph{multiplayer partially observable stochastic game} is defined by a $5$-tuple $\Gamma = \left(\I,\K,\{\A_i\}_{i\in \I},\S,p\right)$, where:
    \begin{itemize}
        \item 
            $\I$ is a finite set of players;

        \item 
            $\K$ is a finite set of states;
            
        \item 
            $\A_i$ is a finite set of actions for Player $i\in\I$ and $\A \coloneqq \prod_{i\in\I}\A_i$ is the set of action profiles;

        \item 
            $\S$ is a finite set of signals;

        \item 
            $p \colon \K \times \A \to \Delta(\K \times \S)$ is the transition function and we write $p(k',s\given k,a) \coloneqq p(k,a)(k',s)$.

    \end{itemize}    
\end{definition} 

\noindent 
An MPOSG is called an MBSG if $|\S|=1$, a POMDP if $|\I|=1$, and a POMC if $|\A|=1$.
Blind MDPs (resp., blind Markov chains) are POMDPs (resp., POMCs) with $|\S|=1$.

\paragraph*{Transition matrix}
    Each action-signal pair $(a,s) \in \A \times \S$ defines a matrix $P(a,s) \in \RR^{|\K| \times |\K|}$, where $P_{k,k'}(a,s)\coloneqq p(k',s\given k,a)$ is the probability of transitioning from $k$ to $k'$ while observing $s$, given that the action profile $a$ is chosen.
    The set of these matrices is denoted by $\P \coloneqq \{ P(a,s) \given (a, s) \in \A \times \S \}$. 
    In the blind setting, the set $\P$ consists of stochastic matrices, i.e., for all $P \in \P$, we have that $\sum_{k'\in \K} P_{k,k'}=1$ for every $k\in \K$ and $P_{k,k'}\ge 0$ for every $k,k'\in \K$.
    In the partially observable setting, the set $\P$ consists of substochastic matrices, i.e., for all $P \in \P$, we have that $\sum_{k'\in \K} P_{k,k'} \le 1$ for every $k\in \K$ and $P_{k,k'}\ge 0$ for every $k,k'\in \K$.

\paragraph*{Game dynamics}
    An MPOSG $\Gamma$ unfolds as follows. 
    Players initially share a common \emph{initial belief} $b_1\in\Delta(\K)$. 
    An initial state $K_1$ is drawn from $b_1$, which remains unobserved.
    At each stage $m \in \NN^*$, each Player $i \in \I$ simultaneously selects an action $A_{m, i}$, which yields the action profile $A_m \coloneqq (A_{m,i})_{i\in\I} \in \A$.
    The next state $K_{m+1}$ and the public signal $S_{m+1}$ are sampled according to $p(K_m, A_m)$.
    Then, all players observe $(A_m, S_{m+1})$, but not $K_{m+1}$.

\paragraph*{History}

    A \emph{history} prior to stage $m$ is a sequence of action profiles and observed signals $h_m = (a_1, s_2, a_2, s_3, \ldots, a_{m-1}, s_{m})$.
    The set of all histories prior to stage $m$ is denoted by $\H_m \coloneqq (\A\times\S)^{m-1}$, with $\H_1\coloneqq\{\emptyset\}$. 
    Given $h_m\in \H_m$ with $m\in \NN^*$, and $(a,s) \in \A\times \S$, the history obtained by appending $(a,s)$ to $h_m$ is denoted by $h_m \times (a,s)$.
    Given $n \in \NN^*$, the mapping that assigns to each history $h_m\in\H_m$ with $m\ge n$ its last $n-1$ action-signal pairs is denoted $\suffix_n\colon \bigcup_{m\ge n}\H_m\to \H_n$, which is given by
    \begin{equation*}
        \suffix_n(h_m)=(a_{m-n+1},s_{m-n+2},\ldots, a_{m-1},s_{m})
    \end{equation*}
    with $\suffix_1(h_m)=\emptyset$ for every $m\in\NN^*$.
    We define the forward product of transition matrices $T\colon \bigcup\limits_{m \in \NN^*} \H_m \to \RR^{|\K| \times |\K|}$ by
    \begin{equation*}
        T(h_{m})\coloneqq P(a_1,s_{2})\cdots P(a_{m-1},s_{m}),
    \end{equation*}
    with the convention that $T(h_1)$ is the identity matrix.
    Given $m\in\NN^*$ and an initial belief $b_1 \in \Delta(\K)$, the set of admissible histories from $b_1$ is defined by
    \[
        \H_m ( b_1 ) 
            \coloneqq 
                \left\{ 
                    h_m \in \H_m \;\middle|\; \sum_{k,k'\in\K} b_1(k) \left( P(a_1,s_2)\cdots P(a_{m-1},s_m) \right)_{k,k'} > 0 
                \right\}.
    \]

\paragraph*{Probability measure}
    Given an initial belief $b_1\in\Delta(\K)$ and a sequence of action profiles, we denote by $\PP^{b_1}$ the probability measure over states and signals induced by $b_1$ and the transition function $p$.
    Given an admissible history $h_m\in\H_m(b_1)$, the conditional distribution $\PP^{b_1}(K_m=\cdot\given H_m=h_m)$ depends only on the action profiles appearing in $h_m$, so we omit the sequence of action profiles from the notation.

\paragraph*{Belief}
    Given an initial belief $b_1\in\Delta(\K)$ and a history $h_m \in \H_m(b_1)$ with $m\in \NN^*$, the \emph{belief} at stage $m$ is the posterior distribution of the current state given the history, that is, $b^{b_1}_{h_m}(\cdot)\coloneqq \PP^{b_1}(K_m = \cdot \given H_m = h_m)$.
    Given $b\in\Delta(\K)$, $a\in\A$, and $s\in\S$, the probability of observing $s$ when $a$ is played at belief $b$ is
    \begin{equation*}
        p(s\given b,a)\coloneqq\sum_{k,k'\in\K}b(k)\,P_{k,k'}(a,s).
    \end{equation*}
    Whenever $p(s\given b,a)>0$, the successor belief $\xi(b,a,s)\in\Delta(\K)$ is given by, for every $k'\in\K$,
    \begin{equation*}
        \xi(b,a,s)(k')\coloneqq \dfrac{\sum_{k\in\K}b(k)\,P_{k,k'}(a,s)}{p(s\given b,a)}.
    \end{equation*}
    In particular, we write $b^{b_1}_{h_1}=b_1$ and $b^{b_1}_{h_m\times(a,s)}=\xi(b^{b_1}_{h_m},a,s)$ for every $h_m\times(a,s)\in\H_{m+1}(b_1)$.


\section{Main Contributions}
\label{Section: Main Results}

This section presents our results on monitorability in \Cref{Subsection: Monitorability} and on robust monitorability in \Cref{Subsection: Model Misspecification}.
The complete proofs are postponed to \Cref{Section: Illustrative Example}, \Cref{Section: Monitorability of MPOSGs with app bounded reachability}, and \Cref{Section: Sufficient Conditions}.

\subsection{Monitorability} 
\label{Subsection: Monitorability}

    This section introduces \emph{monitorability} in MPOSGs and presents our main results.

    \paragraph*{Monitor}
        A monitor is a finite-state machine that takes the players' action profiles and signals as inputs and outputs a belief.      

        \begin{definition}
        A monitor is defined by a $3$-tuple $\M=\left( \X, \phi_o, \phi_u \right)$, where:
            \begin{itemize}
                \item 
                    $\X$ is a finite set of monitor states;

                \item 
                    $\phi_o\colon \X \to \Delta(\K)$ is the monitor output function;

                \item 
                    $\phi_u\colon \X \times \A\times \S \to \X$ is the deterministic monitor update function. 
            \end{itemize}
        \end{definition}
        \noindent A monitor $\M$ with initial state $x_1\in\X$ is denoted by $\M(x_1)$.
        The state after observing a history $h_m\in\H_m$ is denoted by $x^{x_1}_{h_m}\in\X$ and is given recursively by $x^{x_1}_{h_1}\coloneqq x_1$ and $x^{x_1}_{h_m\times(a,s)}\coloneqq\phi_u\left(x^{x_1}_{h_m},a,s\right)$ for every $(a,s)\in\A\times\S$.

        Given an MPOSG $\Gamma$ with initial belief $b_1\in\Delta(\K)$, a monitor $\M(x_1)$ operates as follows.
        At each stage $m \in \NN^*$, the players choose an action profile $a_m\in\A$ and observe a public signal $s_{m+1}\in \S$.
        The monitor then receives $( a_m, s_{m+1} )$ and updates its monitor state $x_m$ deterministically according to $\phi_u$, i.e., $x_{m+1} = \phi_u( x_m, a_m, s_{m+1} )$.
        The monitor outputs $\phi_o( x_{m+1} )$.
        These dynamics are illustrated in Figure~\ref{Figure: Dynamics between players, game, and monitor}.

        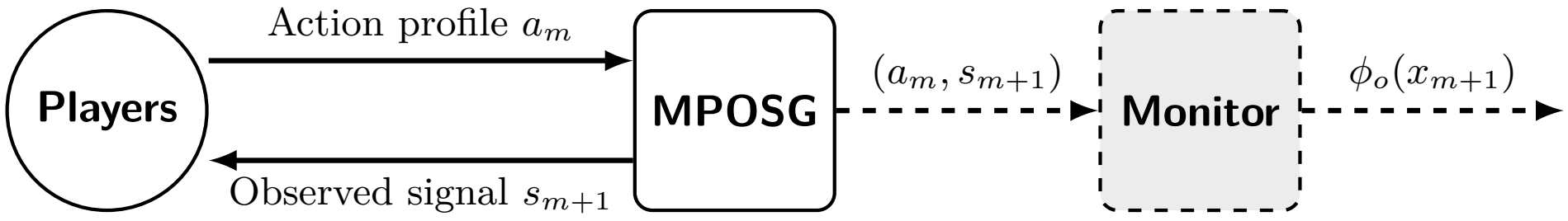
\begin{figure}[ht]
            \centering
            \scalebox{1}{
                \begin{tikzpicture}
                    \tikzset{
                        common/.style={draw, thick, align=center, font=\bfseries\sffamily, inner sep=3pt, rounded corners, fill=white},
                        line/.style={->, thick, >=latex, line width=1.2pt}, monitor/.style={common, draw, dashed, dash pattern=on 3pt off 3pt,
                        fill=gray!15}, dottedline/.style={->, thick, dashed, dash pattern=on 3pt off 3pt, >=latex, line width=1.2pt, color=black}, lbl/.style={font=\small}
                    }
            
                    \def \nodesize{1.6cm}
                    \node[common, circle, minimum size=\nodesize] (dm) {Players};
                    \node[common, rectangle, right=3.4cm of dm, minimum height=\nodesize, minimum width=\nodesize] (mposg) {MPOSG};
                    \node[monitor, right=2.1cm of mposg, minimum height=\nodesize, minimum width=\nodesize] (monitor) {Monitor};
                    \coordinate[right=2.1cm of monitor] (void);
            
                    \draw[line] ([yshift=4mm]dm.east) -- ([yshift=4mm]mposg.west) node[lbl, midway, above]{Action profile $a_m$};
                    \draw[line] ([yshift=-4mm]mposg.west) -- ([yshift=-4mm]dm.east) node[lbl, midway, below] {Observed signal $s_{m+1}$};
                    \draw[dottedline] (mposg) -- (monitor) node[lbl, midway, above] {$(a_{m},s_{m+1})$};
                    \draw[dottedline] (monitor) -- (void) node[lbl, midway, above] {$\phi_o(x_{m+1})$};
                
                \end{tikzpicture}
            }
            \caption{Dynamics between the players, the MPOSG, and the monitor. Solid lines represent the game and dashed lines represent the added monitor.}
            \label{Figure: Dynamics between players, game, and monitor}
        \end{figure}

    \paragraph*{Monitorability} 
        Monitorability asks whether the belief dynamics of an MPOSG can be approximately tracked by a monitor. 

        \begin{definition}
        \label{Definition: Monitorability}
            An MPOSG $\Gamma$ is monitorable if, for every $b_1\in\Delta(\K)$ and $\eps > 0$, there exists a monitor $\M$ with initial state $x_1 \in \X$ such that, for every history $h_m \in \H_m(b_1)$ with $m \in \NN^*$,
            \begin{equation*}       
                \left\| \phi_o\left(x_{h_m}^{x_1}\right) - b^{b_1}_{h_m} \right\|_1 \le \eps.
            \end{equation*}
        \end{definition}

        \noindent A desirable additional property of a monitor is that the support of its output is contained in the support of the belief.
        This property can be assumed without loss of generality, as proven in the next proposition.

        \begin{proposition}\label{Proposition: Support of monitor output}
            If an MPOSG $\Gamma$ is monitorable, then, for every $b_1\in\Delta(\K)$ and $\eps > 0$, there exists a monitor $\M$ with initial state $x_1 \in \X$ such that, for every history $h_m \in \H_m(b_1)$ with $m \in \NN^*$,
            \begin{equation*}
                \left\|\phi_o\left(x^{x_1}_{h_m}\right)-b^{b_1}_{h_m}\right\|_1\le\eps
                \quad\text{and}\quad
                \supp\left(\phi_o\left(x^{x_1}_{h_m}\right)\right)\subseteq\supp\left(b^{b_1}_{h_m}\right).
            \end{equation*}
        \end{proposition}
    
    \paragraph*{Impossibility results}

        We show that MPOSGs are not monitorable in general.
        Our starting point is the observation that blind Markov chains are ``trivially'' monitorable because one only needs to approximate powers of a single stochastic matrix.
        In contrast, adding either actions or signals is already enough to \emph{break} monitorability in general.
        The next theorem summarizes these results.

        \begin{theorem}\label{Theorem: Negative Results on Monitorability}
            The following claims hold:
            \begin{itemize}
                \item 
                    Every blind Markov chain is monitorable; 
                    
                \item
                    There exists a blind MDP with three actions that is not monitorable;

                \item 
                    There exists a POMC with three signals that is not monitorable.
            \end{itemize}
        \end{theorem} 

        \begin{proof}[Proof Sketch]
            We sketch the argument for each claim in turn.
            \vspace{1em}

                \smallskip\noindent\emph{Blind Markov chains.}
                    Recall that the state space of a Markov chain decomposes into transient states and closed communicating classes.
                    Along a long history, the mass on the transient states vanishes, and the belief approaches a periodic sequence of distributions determined by the initial belief.
                    A monitor can therefore be built that tracks the belief exactly during the first stages and then cycles through one period of this sequence.
                    \vspace{1em}

                \smallskip\noindent\emph{Blind MDP.}
                    We construct a blind MDP that no monitor can track.
                    Since a monitor has finitely many states, repeating the same action makes it cycle through the same states.
                    The play proceeds in blocks as follows: one action is repeated until the monitor has completed a chosen number of cycles and then two fixed actions are played to end the block.
                    In the monitor, the beliefs do not depend on the number of cycles that were chosen, since each block starts in the same state of the monitor.
                    In the blind MDP, by contrast, the belief depends on the number of cycles that were chosen.
                    Therefore, the monitor cannot track the belief: it produces the same output in two plays where the beliefs are far apart.
                    \vspace{1em}

                \smallskip\noindent\emph{POMC.}
                    We turn the above blind MDP into a POMC by treating its actions as signals.
                    The two models induce the same belief dynamics and thus the previous claim carries over.
        \end{proof}
        
        See \Cref{Section: Illustrative Example} for the full proof.
    
    \paragraph*{Approximate bounded reachability}

        By \Cref{Theorem: Negative Results on Monitorability}, MPOSGs are not monitorable in general.
        Therefore, we identify a structural condition, called \emph{approximate bounded reachability}, as follows.
        Given $b_1\in\Delta(\K)$, $\eps>0$, $n\in\NN^*$, $m\ge n$, $h_m\in\H_m(b_1)$, and $a\in\A$, we define the set of signals $s$ such that
        $(i)$ $s$ can be observed when $a$ is played after $h_m$,
        $(ii)$ the suffix of length $n$ of the next history $h_m\times(a,s)$ is admissible from $b_1$, and
        $(iii)$ this suffix determines the belief of the next history up to $\eps$:
        \begin{equation*}
            \S^{b_1}_{\eps,n}(h_m,a)\coloneqq\left\{s\in\S\;\middle|\;
            \begin{aligned}
                &p\left(s\givenm b^{b_1}_{h_m},a\right)>0,\\
                &\suffix_n\bigl(h_m\times(a,s)\bigr)\in\H_n(b_1),\\
                &\left\|b^{b_1}_{h_m\times(a,s)}-b^{b_1}_{\suffix_n(h_m\times(a,s))}\right\|_1\le\eps
            \end{aligned}
            \right\}.
        \end{equation*}

        \noindent Using this set, we define the class of MPOSGs with approximate bounded reachability as follows.

        \begin{definition}
        \label{Definition: Bounded reachable MPOSG}
            An MPOSG $\Gamma$ has approximate bounded reachability if, for every $b_1\in \Delta(\K)$ and $\eps > 0$, there exists $m_\eps\in \NN^*$ such that, for every $h_m\in\H_m(b_1)$ with $m\ge m_\eps$ and every $a\in\A$,
            \begin{equation*}
                \sum_{s\in\S^{b_1}_{\eps,m_\eps}(h_m,a)}p\left(s\givenm b^{b_1}_{h_m},a\right)=1.
            \end{equation*}
        \end{definition}

        \begin{theorem}\label{Theorem: Positive Results on Monitorability}
            Every MPOSG with approximate bounded reachability is monitorable.
        \end{theorem}

        \begin{proof}[Proof Sketch]
            We construct a monitor using the approximate bounded reachability property by keeping the suffix of the history as the state of the monitor.
            This state is easy to update and keeps track of the belief by definition.
        \end{proof}

    \paragraph*{Probabilistic approximate bounded reachability}
        We now introduce a natural relaxation of approximate bounded reachability, called \emph{probabilistic approximate bounded reachability}.
        This condition only requires the observed signal to belong to the above set with a probability uniformly bounded away from zero.

        \begin{definition}
        \label{Definition: probabilistic bounded reachable MPOSG}
            An MPOSG $\Gamma$ has probabilistic approximate bounded reachability if, for every $b_1\in \Delta(\K)$ and $\eps > 0$, there exist $m_\eps\in \NN^*$ and $\delta_\eps>0$ such that, for every $h_m\in\H_m(b_1)$ with $m\ge m_\eps$ and every $a\in\A$,
            \begin{equation*}
                \sum_{s\in\S^{b_1}_{\eps,m_\eps}(h_m,a)}p\left(s\givenm b^{b_1}_{h_m},a\right)\ge\delta_\eps.
            \end{equation*}
        \end{definition}

        \noindent The next result shows that probabilistic approximate bounded reachability is a strictly weaker condition than approximate bounded reachability.

        \begin{theorem}
            \label{Theorem: Probabilistic Approximate Bounded Reachability is not Monitorable}
            There exists a POMDP with probabilistic approximate bounded reachability that is not monitorable.
        \end{theorem}
        
        \begin{proof}[Proof Sketch]
            We turn the blind MDP counterexample of \Cref{Theorem: Negative Results on Monitorability} into a POMDP by adding signals that can reveal the current state, independently of the state and of the action.
            Consider $\lambda\in(0,1)$.
            At every stage, with probability $1-\lambda$ an uninformative signal is observed and the state evolves as in the blind MDP, while with probability $\lambda$ the next state is drawn from a fixed distribution of full support and is revealed by the signal.
            Because a revelation occurs with probability $\lambda$ at every stage, we get that probabilistic approximate bounded reachability holds with $m_\eps=2$ and $\delta_\eps=\lambda$.
            Finally, monitorability fails because arbitrarily long admissible histories without revelations mirror the belief dynamics of the blind MDP constructed in \Cref{Theorem: Negative Results on Monitorability}.
        \end{proof}

        \begin{remark}
            In the blind setting, approximate bounded reachability is equivalent to probabilistic approximate bounded reachability.
        \end{remark}

\subsection{Robust Monitorability}
\label{Subsection: Model Misspecification}

    This section introduces \emph{robust monitorability} in MPOSGs and presents our main results.

    \paragraph*{Model misspecification}
        In most applications, the transition function is estimated from data and thus only known approximately.
        Therefore, it is desirable for a single monitor to track the belief under every small perturbation of the transition function.
        This property, called \emph{robust monitorability}, is formalized as follows.

        \begin{definition}
            \label{Definition: Robust monitorability}
            An MPOSG $\Gamma$ is robustly monitorable if, for every $b_1 \in \Delta(\K)$ and $\eps > 0$, there exist a monitor $\M$, $x_1\in \X$, and a threshold $\delta>0$ such that, for every $h_m\in \H_m(b_1)$ with $m\in \NN^*$ and $\widetilde{p} \colon \K \times \A \to \Delta(\K \times \S)$, we have that
            \[
                \max_{(a, s)\in \A \times \S} \left\| P(a, s) - \widetilde{P}(a, s) \right\|_\infty \le \delta
                \quad\Longrightarrow\quad 
                \left\|\phi_o\left(x_{h_m}^{x_1}\right)-\widetilde{b}^{b_1}_{h_m}\right\|_1 \le \eps,
            \]
            where $\widetilde{b}^{b_1}_{h_m}$ is the belief corresponding to the transition $\widetilde{p}$.
        \end{definition}

        \begin{remark}[Admissibility]
            The belief $\widetilde b^{b_1}_{h_m}$ is well-defined only if $h_m$ is admissible under $\widetilde{p}$, whereas the definition only requires $h_m\in\H_m(b_1)$ to be admissible under $p$.
            We show that this is not an issue for small enough thresholds.
            Indeed, define the smallest positive entry of the matrices in $\P$ by 
            \[
                p_{\min}\coloneqq \min \left\{P_{k,k'}(a, s)\;\middle|\; k,k' \in \K,\;a \in \A,\;s \in \S,\;P_{k,k'}(a, s) > 0\right\}.
            \]
            Because MPOSGs have finite sets, we have that $p_{\min}$ is well-defined.
            If we assume that $\delta<p_{\min}$, then $P_{k,k'}(a,s)>0$ implies that $\widetilde{P}_{k,k'}(a,s)\ge P_{k,k'}(a,s)-\delta\ge p_{\min}-\delta>0$.
            Therefore, every positive entry of $P(a,s)$ remains positive in $\widetilde{P}(a,s)$.
            Moreover, because every smaller threshold also satisfies the definition, the threshold $\delta$ can always be chosen smaller than $p_{\min}$.            
            Therefore, we get that every belief $\widetilde b^{b_1}_{h_m}$ in the definition is well-defined.
        \end{remark}

        \begin{theorem}\label{Theorem: Approximate Bounded Reachability is not Robustly Monitorable}
            There exists a blind Markov chain with approximate bounded reachability that is not robustly monitorable.
        \end{theorem}

        \begin{proof}[Proof Sketch]
            We consider a blind Markov chain given by only two sinks.
            This blind Markov chain trivially satisfies approximate bounded reachability, and is not robustly monitorable.
            Indeed, perturbing the transition probabilities, we connect one sink to the other.
            Then, no matter how small the new transition is, the long-term behavior is absorbed in one of the sinks, which makes the system not robustly monitorable.
        \end{proof}

    \paragraph*{Sufficient conditions}

        We present two natural and verifiable conditions for robust monitorability, namely \emph{ergodicity} for MBSGs and \emph{primitivity} for MPOSGs.

        \subparagraph{Ergodicity}
            Following~\cite[Definition 4.4, p. 136]{seneta2006non}, the ergodicity of products of stochastic matrices is defined as follows.

            \begin{definition}\label{Definition: Ergodicity of forward products}
                A sequence of stochastic matrices $\{ P_m \}_{m\ge 1}$ on $\K\times\K$ is ergodic if, for every $k, \overline{k}, k' \in \K$,
                \begin{equation*}
                    \lim_{m\to\infty } \left((P_1 P_2 \cdots P_m)_{k,k'} - (P_1 P_2 \cdots P_m)_{\overline{k},k'}\right) = 0.
                \end{equation*}
            \end{definition}

            \noindent To characterize the ergodic property, we introduce the coefficient of ergodicity $\tau_e$. 
            Given a matrix $P$, define
            \[
                \tau_e(P)\coloneqq\frac{1}{2}\max_{k,\overline{k}\in \K}\sum_{k'\in \K}\left| P_{k,k'} - P_{\overline{k},k'}\right|.
            \]
            By~\cite[Lemma 4.3, p. 139]{seneta2006non}, given $P$ and $Q$ stochastic matrices, we have that $\tau_e(PQ) \le \tau_e(P) \tau_e(Q)$.
            By~\cite[Lemma 4.1, p. 136]{seneta2006non}, ergodicity is equivalent to $\lim_{m\to\infty}\tau_e(P_1 P_2 \cdots P_m)=0$.
            Therefore, we define the class of \emph{ergodic multiplayer blind stochastic games}, which generalizes the two-player setting introduced in~\cite{chatterjee2025ergodic}, as follows.

            \begin{definition}\label{Definition: Ergodic blind stochastic games}
                An MBSG $\Gamma$ is ergodic if, 
                for every $\eps>0$,
                there exists $m_\eps\in \NN^*$ such that, 
                for every $h_{m}\in \H_{m}$ with $m\ge m_\eps$, 
                \begin{equation*}
                    \tau_e\left(T(h_{m})\right)\le \eps.
                \end{equation*}
            \end{definition} 

            \begin{remark}
                Sufficient conditions for ergodicity in MBSGs originate from~\cite{chevalier2017sets, paz1971introduction, seneta2006non,wolfowitz1963products} and a detailed compilation of these conditions was presented in~\cite[Section 3.2]{chatterjee2025ergodic}.
                For example:
                \begin{itemize}
                    \item 
                        A stochastic matrix $P$ is \emph{scrambling} if for every $k,\overline{k}\in \K$, there exists $k'\in \K$ such that $P_{k,k'}> 0$ and $P_{\overline{k},k'}>0$.

                    \item 
                        A stochastic matrix $P$ is \emph{Markov} if there exists $k'\in \K$ such that $P_{k,k'}>0$ for every $k\in \K$.  
                \end{itemize}
            \end{remark}
                            
            \begin{theorem}\label{Theorem: Ergodic implies ABR and robust monitorability}
                Every ergodic MBSG has approximate bounded reachability and is robustly monitorable.
            \end{theorem}

            \begin{proof}[Proof Sketch]
                We first show that ergodic MBSGs are highly mixing, meaning that the belief dynamics become progressively independent of the initial beliefs.
                Specifically, for any two initial beliefs and any sufficiently long sequence of action profiles, the resulting beliefs are close.
                Noting that histories correspond to sequences of action profiles, and therefore every history is admissible, we deduce the approximate bounded reachability property.
                Next, we prove that the highly mixing property guarantees that small perturbations of the transition function generate beliefs that remain close to the original beliefs.
                Finally, because approximate bounded reachability yields monitorability of ergodic MBSGs, this stability ensures that the same monitor can also track the perturbed beliefs.
                Therefore, we deduce that ergodic MBSGs are robustly monitorable.
            \end{proof}

        \subparagraph{Primitivity}
            Following~\cite{cohen1982sets}, a nonnegative matrix $P$ is \emph{primitive} if there exists $m\in \NN^*$ such that all entries of $P^m$ are strictly positive.
            This definition extends naturally to a set of matrices as follows.

            \begin{definition}
                A set of nonnegative matrices $\{ P_a \}_{a \in \A}$ is primitive if there exists $m \in \NN^*$ such that, for every $(a_1, a_2, \ldots, a_{m}) \in \A^m$, all entries of the matrix $P_{a_1} P_{a_2} \cdots P_{a_m}$ are strictly positive. 
            \end{definition}

            \noindent To characterize the primitive property, we introduce the coefficient of primitivity $\tau_p$, also called the Birkhoff coefficient~\cite{seneta2006non}.
            Consider a nonnegative matrix $P$. 
            If the minimum entry of $P$ is zero, then define $\tau_p(P) \coloneqq 1$.
            Otherwise, if the minimum entry of $P$ is strictly positive, then define 
            \begin{align*}
                \tau_p(P)
                    \coloneqq \frac
                        {1-[\psi(P)]^{1/2}}
                        {1+[\psi(P)]^{1/2}}
                    =\tanh \left[ \dfrac{1} {4} \log \left( \dfrac{1} {\psi(P)} \right) \right],
            \end{align*}
            where $\psi(P) \coloneqq \min_{ k, \overline{k} ,k' ,k'' \in \K } \frac {P_{ k , k' } P_{ \overline{k} , k'' } }{P_{\overline{k},k'} P_{k,k''}}$.
            By~\cite[p. 83]{seneta2006non}, given positive matrices $P$ and $Q$, we have that $\tau_p(PQ) \le \tau_p(P) \tau_p(Q)$.
            The primitivity condition is equivalent to 
            \[
                \lim_{m \to \infty} \max_{(a_1, \ldots, a_m) \in \A^m} \tau_p\left(P_{a_1} P_{a_2} \cdots P_{a_m}\right) = 0.
            \]
            Therefore, we define the class of \emph{primitive MPOSGs} as follows.

            \begin{definition}\label{Definition: hidden stochastic game primitive}
                An MPOSG $\Gamma$ is primitive if, 
                for every $\eps>0$,
                there exists $m_\eps\in \NN^*$ such that, 
                for every $h_{m}\in \H_{m}$ with $m \ge m_\eps$, 
                \begin{equation*}
                    \tau_p \left(T(h_{m})\right)\le \eps.
                \end{equation*}
            \end{definition} 

            \begin{remark}
                Necessary and sufficient conditions for a set of nonnegative matrices to be primitive are given in~\cite{cohen1982sets}.
                For example, an MPOSG in which every coordinate of every matrix $P \in \P$ is strictly positive is primitive.
            \end{remark}

            \begin{theorem}\label{Theorem: Primitive implies ABR and robust monitorability}
                Every primitive MPOSG has approximate bounded reachability and is robustly monitorable.
            \end{theorem}

            \begin{proof}[Proof Sketch]
                Consider a primitive MPOSG with initial belief $b_1\in \Delta(\K)$ and $\eps>0$.
                By primitivity, we choose $m_\eps$ such that $\tau_p(T(h_{m_\eps}))\le \eps/2$ for every history $h_{m_\eps}\in \H_{m_\eps}$.
                It follows that, for every pair of beliefs $b_1, b_1'\in\Delta(\K)$, conditioning on the same history of length $m_\eps$ yields beliefs that are $\eps$-close.
                By primitivity, we have that $\suffix_{m_\eps}(h_m)$ is admissible from $b_1$, and we deduce that a primitive MPOSG has approximate bounded reachability.
                Because primitive MPOSGs are highly mixing, small perturbations to the transition function $p$ generate beliefs that remain close to the original beliefs.
                Therefore, we deduce that primitive MPOSGs are robustly monitorable.
            \end{proof}

            \noindent Finally, we prove that one can algorithmically verify the primitivity (resp., ergodicity) condition in MPOSGs (resp., MBSGs).

            \begin{theorem}\label{Theorem: Verifying Primitive and Ergodic is PSPACE}
                Verifying either primitivity or ergodicity conditions can be done in \textnormal{PSPACE}.
            \end{theorem}

            \begin{proof}[Proof Sketch]
                By~\cite{paz1971introduction} and~\cite{cohen1982sets}, each condition is equivalent to the existence of a length, exponential in $|\K|$, at which every product of transition matrices is scrambling for ergodic MBSGs and strictly positive for primitive MPOSGs.
                Both properties depend only on the supports of these products, which are obtained by Boolean multiplications of the support matrices of the transition matrices.
                Therefore, a nondeterministic algorithm decides the negation of either property at a fixed length while storing only the support of the current product and a counter, which requires polynomial space.
                We conclude by Savitch's theorem~\cite{savitch1970relationships}.
            \end{proof}

            \begin{remark}[Ergodic vs Primitive]
                The distinction between ergodicity and primitivity is especially important in the partially observable setting.
                In particular, ergodicity in the partially observable setting does not by itself lead to a proof of \Cref{Theorem: Primitive implies ABR and robust monitorability}.
                Indeed, for a fixed action-signal pair $(a,s)\in \A\times \S$, the transition matrix $P(a,s)$ is substochastic in general.
                By definition, its row sum is the probability of observing signal $s$ after action profile $a$ has been chosen, conditional on the current state.
                If, for every state and action profile, at least two signals can occur with positive probability, then the transition matrix is strictly substochastic.
                Therefore, products of such transition matrices tend to the zero matrix and the ergodic property holds trivially.
                However, a renormalization must be taken into account in the partially observable setting.
                Thus, the relevant object is not the unnormalized product of transition matrices alone, but the belief obtained after renormalization through Bayes' rule.
                Finally, we observe that an ergodic MBSG need not satisfy the primitivity condition.
                For example, if every transition matrix of an MBSG has exactly one strictly positive column, then it satisfies the ergodic condition.
                However, because some coordinates can remain zero for every history, this MBSG is not primitive.
            \end{remark}
            
    
\section{Proof of Impossibilities}\label{Section: Illustrative Example}

We prove \Cref{Theorem: Negative Results on Monitorability}, i.e., blind Markov chains are monitorable, but extending blind Markov chains by adding either actions or signals breaks monitorability.

\begin{figure}[H]
    \centering
    \begin{subfigure}[t]{0.3\linewidth}
        \centering
        \begin{tikzpicture}[->,>=stealth',shorten >=1pt,auto, thick,
            arrow style/.style={->, thick, >=stealth'},
            node style/.style={circle, fill=white, draw, minimum size=1.2cm, font=\sffamily\large\bfseries}]
            \node[node style] (L) at (0,-0.5) {L};
            \node[node style] (R) at (2.6,-0.5) {R};
            \node[node style] (D) at (2.6,-3.1) {D};

            \path[every node/.style={font=\sffamily\small}, arrow style]
            (L) edge [loop below] node {1/2} (L)
            (R) edge [loop below] node {1} (R)
            (D) edge [loop left] node {1} (D)
            (L) edge node {1/2} (R);
        \end{tikzpicture}
        \caption{\Approach}
        \label{Figure: action approach}
    \end{subfigure}
    \hfill
    \begin{subfigure}[t]{0.3\linewidth}
        \centering
        \begin{tikzpicture}[->,>=stealth',shorten >=1pt,auto, thick,
            arrow style/.style={->, thick, >=stealth'},
            node style/.style={circle, fill=white, draw, minimum size=1.2cm, font=\sffamily\large\bfseries}]
            \node[node style] (L2) at (0,-0.5) {L};
            \node[node style] (R2) at (2.6,-0.5) {R};
            \node[node style] (D2) at (2.6,-3.1) {D};

            \path[every node/.style={font=\sffamily\small}, arrow style]
            (L2) edge [loop below] node {1} (L2)
            (R2) edge node {1} (L2)
            (D2) edge [loop left] node {1} (D2);
        \end{tikzpicture}
        \caption{\Restart}
        \label{Figure: action restart}
    \end{subfigure}
    \hfill
    \begin{subfigure}[t]{0.3\linewidth}
        \centering
        \begin{tikzpicture}[->,>=stealth',shorten >=1pt,auto, thick,
            arrow style/.style={->, thick, >=stealth'},
            node style/.style={circle, fill=white, draw, minimum size=1.2cm, font=\sffamily\large\bfseries}]
            \node[node style] (L3) at (-0.6,-0.5) {L};
            \node[node style] (R3) at (2,-0.5) {R};
            \node[node style] (D3) at (2,-3.1) {D};

            \path[every node/.style={font=\sffamily\small}, arrow style]
            (R3) edge [loop below] node {1} (R3)
            (D3) edge [loop left] node {1} (D3)
            (L3) edge node {1} (D3);
        \end{tikzpicture}
        \caption{\Commit}
        \label{Figure: action commit}
    \end{subfigure}
    \caption{The transitions in $\Gamma$ for the actions (\subref{Figure: action approach}) $\Approach$, (\subref{Figure: action restart}) $\Restart$, and (\subref{Figure: action commit}) $\Commit$.}
    \label{Figure: Multiple graphs}
\end{figure}
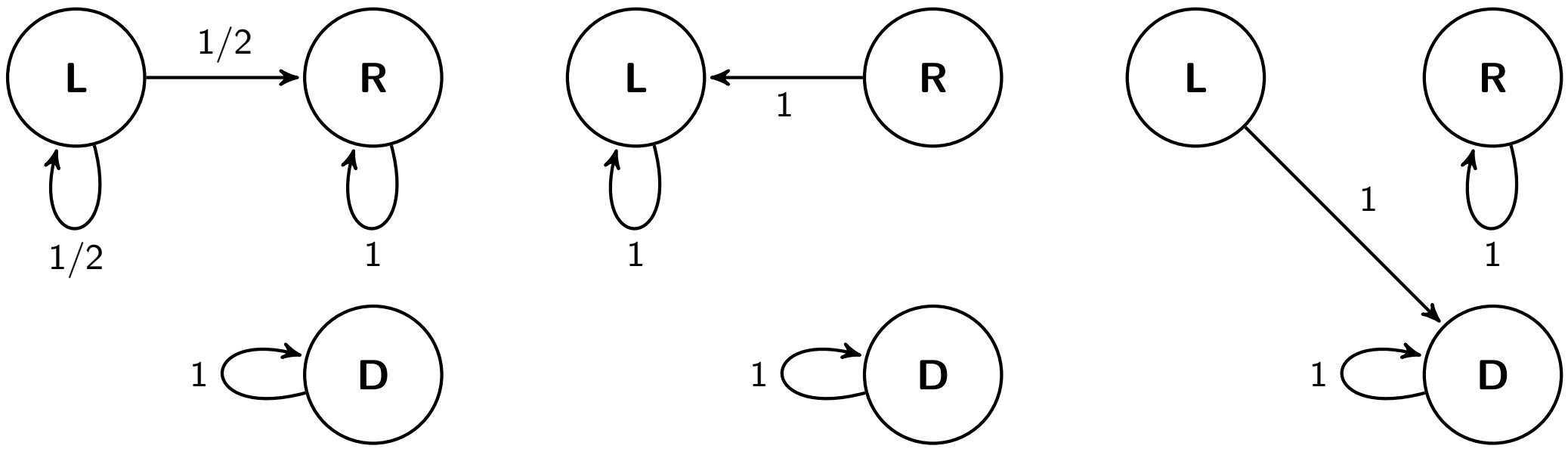

\begin{proof}[Proof of \Cref{Theorem: Negative Results on Monitorability}]
    We prove each claim of the theorem in turn.

    \smallskip\noindent\emph{Blind Markov chains.}
        Consider a blind Markov chain $\Gamma$ with initial belief $b_1\in \Delta(\K)$.
        Because $\K$ is finite, we can decompose it into transient states and closed communicating classes $C_1,\ldots,C_q$.
        For every communicating class $C_j$, let $d_j$ denote its period and let $D$ be the least common multiple of $(d_1,\ldots,d_q)$.
        Then, by~\cite[Theorem 1.8.5, p. 44]{norris1998markov}, for every $b_1\in \Delta(\K)$ and transition matrix $P$, there exist probability distributions $\pi_0,\ldots,\pi_{D-1}\in \Delta(\K)$ such that
        \[
            \left\|b_1^\top P^m-\pi_{m \bmod D}\right\|_1 \xrightarrow[m\to\infty]{} 0.
        \]
        Therefore, for every $\eps > 0$, there exists $m_\eps \in \NN^*$ such that, for every $m \ge m_\eps$,
        \begin{equation*}
            \left\|b_1^\top P^m-\pi_{m \bmod D}\right\|_1\le \eps.
        \end{equation*}
        We define the monitor $\M=(\X,\phi_o,\phi_u)$, where the set of monitor states is defined by
        \[
            \X \coloneqq [0 \until m_\eps-1] \cup
            \left\{(m_\eps,r)\,\middle|\, r\in[0\until D-1]\right\}.
        \]
        The update function $\phi_u\colon \X\to \X$ is defined by
        \begin{align*}
            \phi_u(x) \coloneqq \left\{
            \begin{array}{ll}
                x+1
                    & \mbox{if } x\in \left[0\until m_\eps-2\right],\\
                (m_\eps,m_\eps \bmod D)
                    & \mbox{if } x=m_\eps-1,\\
                (m_\eps,(r+1) \bmod D)
                    & \mbox{if } x=(m_\eps,r).
            \end{array}
            \right.
        \end{align*}
        The output function $\phi_o\colon \X\to \Delta(\K)$ is defined by
        \begin{align*}
            \phi_o(x) \coloneqq \left\{
            \begin{array}{ll}
                b_1^\top P^{x}
                    & \mbox{if } x\in \left[0\until m_\eps-1\right],\\
                \pi_r & \mbox{if } x=(m_\eps,r).
            \end{array}
            \right.
        \end{align*}
        The initial monitor state is $x_1\coloneqq 0$.
        For every $m\in \NN^*$ and history $h_m\in \H_m(b_1)$, we have that $b^{b_1}_{h_m}=b_1^\top P^{m-1}$ and
        \begin{align*}
            \phi_o\left(x^{x_1}_{h_m}\right) = \left\{
            \begin{array}{ll}
                b_1^\top P^{m-1}
                    & \mbox{if } m\in \left[1\until m_\eps\right],\\
                \pi_{(m-1) \bmod D}
                    & \mbox{if } m\ge m_\eps+1.
            \end{array}
            \right.
        \end{align*}
        Because $\left\|b^{b_1}_{h_m}-\phi_o\left(x^{x_1}_{h_m}\right)\right\|_1 \le \eps$ for every $h_m\in \H_m(b_1)$ with $m\in \NN^*$, we deduce that every blind Markov chain is monitorable.

    \smallskip\noindent\emph{Blind MDPs.}
        Consider the blind MDP $\Gamma=(\K,\A, p)$, where:
        \begin{itemize}
            \item 
                $\K=\{\texttt{Left, Right, Down}\}$;
            \item 
                $\A=\{\texttt{Commit, Restart, Approach}\}$;
            \item 
                $p\colon\K\times \A\to\Delta(\K)$ is the probability transition function. 
                The transition probabilities are defined in \Cref{Figure: Transition Probabilities for the blind MDPs}.
        \end{itemize}
        See \Cref{Figure: Multiple graphs} for an illustration.
        We show that this blind MDP is not monitorable.\\
        
        \begin{table}[ht!]
            \caption{Transition probabilities for $\Gamma$.}
            \label{Figure: Transition Probabilities for the blind MDPs}

            \centering
            \begin{tabular}{lccc ccc ccc}
                \toprule
                & \multicolumn{3}{c}{\Commit} & \multicolumn{3}{c}{\Restart} & \multicolumn{3}{c}{\Approach} \\ 
                \cmidrule(lr){2-4} \cmidrule(lr){5-7} \cmidrule(lr){8-10}
                & \Left & \Right & \Down & \Left & \Right & \Down & \Left & \Right & \Down \\ 
                \midrule
                \Left  & 0 & 0 & 1 & 1 & 0 & 0 & $\frac{1}{2}$ & $\frac{1}{2}$ & 0 \\ 
                \Right & 0 & 1 & 0 & 1 & 0 & 0 & 0 & 1 & 0 \\ 
                \Down  & 0 & 0 & 1 & 0 & 0 & 1 & 0 & 0 & 1 \\ 
                \bottomrule
            \end{tabular}
        \end{table}
        
        Consider the initial belief $b_1=\delta_\Left$ and let $\M$ be an arbitrary monitor with initial state $x_1$.
        Given a sequence $(i_m)_{m \ge 1} \subseteq \NN$, define the sequence of actions as follows.
        \begin{itemize}
            \item
                [1.] Play action $\Approach$ until the monitor enters a cycle and then completes this cycle $i_m$ times, i.e., returns $i_m$ times to the monitor state at which it entered the cycle;

            \item
                [2.] Play action $\Commit$;

            \item 
                [3.] Play action $\Restart$;

            \item
                [4.] Proceed to block $m+1$.

        \end{itemize}
        \noindent Given $m\in\NN^*$, let $n_m$ be the number of times action $\Approach$ is played during block $m$, which depends on $i_m$, on the number of stages before the monitor enters the cycle, and on the length of this cycle.
        The crucial observation is that the belief dynamics of the blind MDP depend on the sequence $(i_m)_{m \ge 1}$ and can converge to different beliefs, while the dynamics of the monitor state are independent of $(i_m)_{m \ge 1}$.

        \text{}

        We first prove by induction on $m\in \NN^*$ that the belief at the beginning of block $m$ is 
        \begin{equation}
            \alpha_m\delta_\Left+(1-\alpha_m)\delta_\Down \quad\text{ and }\quad\alpha_1=1.
            \label{Equation: Belief at the beginning of blocks}
        \end{equation}

        \noindent\underline{Base case:}
            Because $b_1=\delta_\Left$, the claim holds with $\alpha_1=1$.

        \text{}

        \noindent\underline{Inductive case:}
            We now assume that the claim holds for some $m\in\NN^*$.
            By \Cref{Figure: Transition Probabilities for the blind MDPs}, the belief after playing action $\Approach$ for $n_m$ stages is
            \[
                \alpha_m2^{-n_m}\delta_\Left+\alpha_m\left(1-2^{-n_m}\right)\delta_\Right+(1-\alpha_m)\delta_\Down.
            \]
            Then, action $\Commit$ moves the mass on $\Left$ to $\Down$ and action $\Restart$ moves the mass on $\Right$ to $\Left$.
            Therefore, the belief at the beginning of block $m+1$ is
            \[
                \alpha_m\left(1-2^{-n_m}\right)\delta_\Left+\left(1-\alpha_m+\alpha_m2^{-n_m}\right)\delta_\Down.
            \]
            We deduce that the claim holds for $m+1$ with $\alpha_{m+1}=\alpha_m\left(1-2^{-n_m}\right)$, which concludes the induction.
        
        \text{}

        We now show that the belief dynamics depend on the sequence $(i_m)_{m \ge 1}$.
        On the one hand, if the sequence $(i_m)_{m \ge 1}$ is constant, then the sequence $(n_m)_{m\ge 1}$ is bounded because the monitor has finitely many states.
        Because $\alpha_{m+1}=\alpha_m\left(1-2^{-n_m}\right)$ and $\alpha_1=1$, we have that, for every $m\in\NN^*$,
        \[
            \alpha_m=\prod_{\ell=1}^{m-1}\left(1-2^{-n_\ell}\right).
        \]
        Therefore, we obtain that $\alpha_m\to 0$ as $m\to \infty$.
        By \cref{Equation: Belief at the beginning of blocks}, we deduce that the belief converges to the Dirac measure on $\Down$.
        On the other hand, if the sequence $(i_m)_{m \ge 1}$ grows sufficiently fast, then $\sum_{m\in \NN^*}2^{-n_m}\le \sum_{m\in \NN^*}2^{-i_m}\le 1/4$ because $n_m\ge i_m$ for every $m\in\NN^*$.
        Then, we have that, for every $m\in \NN^*$,
        \[
            \alpha_m\ge 1-\sum_{\ell=1}^{m-1}2^{-n_\ell}\ge \frac{3}{4}.
        \]
        By \cref{Equation: Belief at the beginning of blocks}, we get that the belief visits a close neighborhood of $b_1$ infinitely often.        
        In contrast, the monitor state at the beginning of each block is independent of the sequence $(i_m)_{m \ge 1}$, because the actions $\Approach$ of block $m$ leave the monitor in the state at which it entered the cycle.
        At the beginning of each block, the monitor thus outputs the same belief for a constant sequence and for a sequence that grows sufficiently fast. 
        Therefore, this output cannot remain close to both beliefs.
        Because the monitor $\M$ with initial state $x_1\in \X$ was arbitrary, we deduce that the blind MDP is not monitorable.

    \smallskip\noindent\emph{POMCs.}
        Based on the previous blind MDP $\Gamma$, we build a POMC by taking each action of the blind MDP as a signal of the POMC that occurs with equal probability.
        Formally, we define $\overline{\Gamma}=(\overline{\K},\overline{\S},\overline{p})$ as follows:
        \begin{itemize}
            \item 
                $\overline{\K} \coloneqq \K \times \A = \{ (k, a) \,|\, k \in \K, a \in \A \}$ is the set of states;
            \item 
                $\overline{\S} \coloneqq\A$ is the set of signals;
            \item 
                $\overline{p}\colon\overline{\K}\to\Delta(\overline{\K}\times \overline{\S})$ is the transition function defined by
                \begin{equation*}
                    \overline{p}((k', a'), \overline{s} \given k,a) \coloneqq \frac{1}{3} p(k' \given k,a')\textbf{1}_{\{\overline{s}=a'\}}, 
                \end{equation*}
                for every $(k,a),(k',a') \in\overline{\K}$ and $\overline{s}\in \overline{\S}$.
        \end{itemize}

        Fix an initial belief $b_1 \in \Delta(\K)$ and set $\overline{b}_1((k, a)) \coloneqq b_1(k) / 3$, with $(k, a) \in \overline{\K}$. 
        We denote in $\overline{\Gamma}$ the set of histories at stage $m$ by $\overline{\H}_m \coloneqq(\overline{\S})^{m-1}$ with $\overline{\H}_1=\{\emptyset\}$.
        Recall that $b^{b_1}_{h_m}$ (resp., $\overline{b}^{\overline{b}_1}_{\overline{h}_m}$) is the belief after observing history $h_m$ (resp., $\overline{h}_m$) in $\Gamma$ (resp., $\overline{\Gamma}$).
        For every $m\in \NN^*$, denote the marginal belief on $\K$ in $\overline{\Gamma}$ by, for every $k\in \K$, 
        \begin{equation*}
            \pi_\K \left( \overline{b}^{\overline{b}_1}_{\overline{h}_m} \right)(k) \coloneqq \sum_{a \in \A} \overline{b}^{\overline{b}_1}_{\overline{h}_m}(k,a).
        \end{equation*}
        We show that, for every history $h_m \in \H_m$ with $m \in \NN^*$, we have that
        \begin{equation}
            \pi_\K \left( \overline{b}^{\overline{b}_1}_{\overline{h}_m} \right)(\cdot) = b^{b_1}_{h_m}(\cdot) \,.
             \label{Equation: Equality for induction argument}
        \end{equation}
        For $\overline{\Gamma}$, given $\overline{b}_1\in \Delta(\overline{\K})$, denote the unique probability measure on plays $(\overline{\K}\times \overline{\S})^{\NN}$ by $\overline\PP^{\overline{b}_1}$.\\
        
        Our argument proceeds by induction on $m\in \NN^*$.\\

        \noindent \underline{Base case:} 
        For $m = 1$, we get that, for every $k\in \K$,
        \[
            \pi_\K \left( \overline{b}^{\overline{b}_1}_{\overline{h}_m} \right)(k) 
                = \pi_\K \left( \overline{b}_1 \right)(k) 
                = \sum_{a \in \A} \overline{b}_1(k, a) 
                = \sum_{a \in \A} \dfrac{b_1(k)}{3} = b_1(k).
        \]

        \noindent \underline{Inductive case:}
        Assume that \cref{Equation: Equality for induction argument} holds for some integer $m \in \NN^*$.
        Consider $h_{m+1} = h_m \times a_{m}$ and $\overline{h}_{m+1}=\overline{h}_m\times s_{m+1}$ with $a_i=s_{i+1}$ by construction.
        Then, 
        \begin{align*}
            &\pi_\K \left( \overline{b}^{\overline{b}_1}_{\overline{h}_{m+1}} \right)(\cdot)\\
                &= \sum_{a \in \A} \overline{b}^{\overline{b}_1}_{\overline{h}_{m+1}}(\cdot, a) 
                    &&\left(\text{def. }\pi_\K\right)\\
                &= \sum_{a \in \A} \overline{\PP}^{\overline{b}_1}\left( \overline{K}_{m+1} = (\cdot, a) \given \overline{H}_{m+1}=\overline{h}_{m+1} \right) 
                    &&(\text{rewriting}) \\
                &= \sum_{\substack{a \in \A\\ (k, a') \in \overline{\K}}} 
                    \overline{\PP}^{\overline{b}_1}\left( \overline{K}_{m + 1} = (\cdot, a) \given \overline{K}_{m} = (k, a'),\,\overline{H}_{m+1}=\overline{h}_{m+1} \right) \\ 
                    &\qquad\qquad\qquad\qquad\cdot 
                    \overline{\PP}^{\overline{b}_1}\left( \overline{K}_{m} = (k, a') \given  \overline{H}_{m+1}=\overline{h}_{m+1} \right) 
                    &&(\text{conditioning}) \\
                &= \sum_{\substack{a \in \A\\ (k, a') \in \overline{\K}}} 
                    \overline{\PP}^{\overline{b}_1}\left( \overline{K}_{m + 1} = (\cdot, a) \given \overline{K}_{m} = (k, a'), \,\overline{H}_{m+1}=\overline{h}_{m+1} \right) \\    
                    &\qquad\qquad\qquad\qquad\cdot 
                    \overline{\PP}^{\overline{b}_1}\left( \overline{K}_{m} = (k, a') \given \overline{H}_{m}=\overline{h}_{m} \right) 
                    &&(\text{independence}) \\
                &=\sum_{\substack{a \in \A\\ (k, a') \in \overline{\K}}} 
                    \overline{\PP}^{\overline{b}_1}\left( \overline{K}_{m + 1} = (\cdot, a) \given \overline{K}_{m} = (k, a'), \,\overline{H}_{m+1}=\overline{h}_{m+1} \right) \; \overline{b}^{\overline{b}_1}_{\overline{h}_{m}}(k, a') 
                    &&(\text{def. } \overline{b}^{\overline{b}_1}_{\overline{h}_{m}}) \\
                &= \sum_{\substack{a \in \A\\ (k, a') \in \overline{\K}}} 
                    \overline{\PP}^{\overline{b}_1}\left( \overline{K}_{m + 1} = (\cdot, a) \given \overline{K}_m = (k, a'),\,\overline{S}_{m+1}=\overline{s}_{m+1} \right) \; 
                \overline{b}^{\overline{b}_1}_{\overline{h}_{m}}(k, a') 
                    &&(\text{independence}) \\
                &= \sum_{\substack{a, a' \in \A\\ k \in \K}} 
                    \overline{\PP}^{\overline{b}_1}\left( \overline{K}_{m + 1} = (\cdot, a) \given K_m = k,\,\overline{S}_{m+1}=\overline{s}_{m+1} \right) \; \overline{b}^{\overline{b}_1}_{\overline{h}_{m}}(k, a') 
                    &&(\text{independence}) \\
                &= \sum_{\substack{k \in \K\\ a \in \A}} 
                    \overline{\PP}^{\overline{b}_1}\left( \overline{K}_{m + 1} = (\cdot, a) \given K_m = k,\,\overline{S}_{m+1}=\overline{s}_{m+1} \right) \; \sum_{a' \in \A} \overline{b}^{\overline{b}_1}_{\overline{h}_{m}}(k, a') 
                    &&(\text{distributing}) \\
                &= \sum_{k \in \K} p(\cdot \given k,a_m) \; 
                    \pi_\K \left( \overline{b}^{\overline{b}_1}_{\overline{h}_m} \right)(k) 
                    &&(\text{def.}) \\
                &= \sum_{k \in \K} p(\cdot \given k, a_{m}) \; b^{b_1}_{h_{m}}(k)
                    &&(\text{induction})\\
                &= b^{b_1}_{h_{m+1}}(\cdot).
                    &&(\text{total probability})
        \end{align*}
        Therefore, the belief dynamics in $\overline{\Gamma}$ evolve as in $\Gamma$ when observing the same history. 
        To conclude, if $\overline{\Gamma}$ is monitorable, then composing its monitor output with the marginal mapping $\pi_\K\colon \Delta\left(\overline{\K}\right)\to \Delta(\K)$ would guarantee that $\Gamma$ is monitorable.
        Because this contradicts the second statement, we deduce that $\overline{\Gamma}$ is not monitorable.
\end{proof}

\section{Proofs of Approximate Bounded Reachability Conditions}\label{Section: Monitorability of MPOSGs with app bounded reachability}

We prove \Cref{Theorem: Positive Results on Monitorability}, i.e., approximate bounded reachability implies monitorability.

\begin{proof}[Proof of \Cref{Theorem: Positive Results on Monitorability}]

        Consider an MPOSG $\Gamma$ with approximate bounded reachability, an initial belief $b_1\in\Delta(\K)$, $\eps > 0$, and $m_\eps\in \NN^*$ given by approximate bounded reachability.
        We construct the monitor $\M=(\X_\eps,\phi_o,\phi_u)$, where:
        \begin{itemize}
            \item 
                $\X_\eps$ is the set of monitor states defined by
                \begin{equation*}
                    \X_\eps\coloneqq \bigcup_{m=1}^{m_\eps}\; \left\{ ( b_1, h_m ) \given h_m \in \H_m(b_1) \right\} ;
                \end{equation*}
                
            \item
                $\phi_o\colon \X_\eps\to\Delta(\K)$ is the monitor output function defined by, for every $x=(b_1,h_m)\in\X_\eps$ with $m\in [1 \until m_\eps]$,
                \begin{equation*}
                    \phi_o(x)(\cdot)\coloneqq\PP^{b_1}(K_m = \cdot \given H_m = h_m);
                \end{equation*}

            \item
                $\phi_u\colon \X_\eps\times\A\times\S\to\X_\eps$ is the deterministic monitor update function defined by, for every $x=(b_1,h_m)\in \X_\eps$ with $m\in [1\until m_\eps]$, action profile $a\in\A$, and signal $s\in\S$,
                \begin{equation*}
                    \phi_u(x,a,s)\coloneqq
                    \begin{cases}
                        \left(b_1,h_m\times (a,s)\right)&
                            \text{if } m\in[1\until m_\eps-1]\text{ and } h_m\times (a,s)\in \H_{m+1}(b_1),\\
                        \left(b_1,\suffix_{m_\eps}(h_m\times(a,s))\right) &
                            \text{if } m=m_\eps \text{ and } \suffix_{m_\eps}(h_m\times (a,s))\in \H_{m_\eps}(b_1),\\
                        x & \text{otherwise}.
                    \end{cases}
                \end{equation*}

        \end{itemize}
        We write $\M(b_1)$ by setting the initial monitor state as $x_1\coloneqq(b_1,\emptyset)$.
        
        We first show that, for every history $h_m \in \H_m(b_1)$ with $m \ge m_\eps$, 
        \begin{equation}
            \suffix_{m_\eps}(h_{m}) \in \H_{m_\eps}(b_1)\quad \text{and}\quad\left\| b^{b_1}_{h_m} - b^{b_1}_{\suffix_{m_\eps}(h_{m})} \right\|_1 \le \eps.
            \label{Equation: Pathwise ABR}
        \end{equation}
        If $m=m_\eps$, then $\suffix_{m_\eps}(h_m)=h_m$ and thus both properties hold.
        We now consider $m>m_\eps$.
        Given $h_m=h_{m-1}\times(a,s)\in\H_m(b_1)$ with $h_{m-1}\in\H_{m-1}(b_1)$, we prove by contradiction that $s\in\S^{b_1}_{\eps,m_\eps}(h_{m-1},a)$.
        Assume that $s\notin\S^{b_1}_{\eps,m_\eps}(h_{m-1},a)$.
        By definition of the belief, we have that
        \begin{equation}
            \sum_{k,k'\in\K}b_1(k)\,T_{k,k'}(h_m)
                =p\left(s\givenm b^{b_1}_{h_{m-1}},a\right)\sum_{k,k'\in\K}b_1(k)\,T_{k,k'}(h_{m-1}).
                \label{Equation: Positive Probability}
        \end{equation}
        Because $h_m\in\H_m(b_1)$, the left-hand side of \eqref{Equation: Positive Probability} is positive and thus $p\left(s\givenm b^{b_1}_{h_{m-1}},a\right)>0$.
        By assumption, we have that $\S^{b_1}_{\eps,m_\eps}(h_{m-1},a)\subseteq\S\setminus\{s\}$.
        Therefore,
        \begin{equation*}
            \sum_{s'\in\S^{b_1}_{\eps,m_\eps}(h_{m-1},a)}p\left(s'\givenm b^{b_1}_{h_{m-1}},a\right)
                \le\sum_{s'\in\S\setminus\{s\}}p\left(s'\givenm b^{b_1}_{h_{m-1}},a\right)
                =1-p\left(s\givenm b^{b_1}_{h_{m-1}},a\right)
                <1.
        \end{equation*}
        This contradicts the approximate bounded reachability condition and thus $s\in\S^{b_1}_{\eps,m_\eps}(h_{m-1},a)$.
        By definition of $\S^{b_1}_{\eps,m_\eps}(h_{m-1},a)$ and because $h_m = h_{m-1}\times(a,s)$, we get that $\suffix_{m_\eps}(h_m)=\suffix_{m_\eps}(h_{m-1}\times(a,s))\in\H_{m_\eps}(b_1)$ and
        \begin{equation*}
            \left\| b^{b_1}_{h_m} - b^{b_1}_{\suffix_{m_\eps}(h_m)} \right\|_1
                =\left\| b^{b_1}_{h_{m-1}\times(a,s)} - b^{b_1}_{\suffix_{m_\eps}(h_{m-1}\times(a,s))} \right\|_1
                \le\eps.
        \end{equation*}

        We now prove that $\M(b_1)$ is a witness of the monitorability of $\Gamma$, i.e., for every history $h_m \in \H_m(b_1)$ with $m \in \NN^*$,
        \begin{equation*}
            \left\| \phi_o\left(x_{h_m}^{x_1}\right) - b^{b_1}_{h_m} \right\|_1 \le \eps.
        \end{equation*}
        When $m \in [1 \until m_\eps]$, the monitor is constructed such that, for every history $h_m \in \H_m(b_1)$, $x^{x_1}_{h_m}=(b_1,h_m)$.
        By definition of $\phi_o$,
        \begin{equation*}
            \left\|b^{b_1}_{h_m}-\phi_o\left(x^{x_1}_{h_m}\right)\right\|_1 = 0.
        \end{equation*}

        When $m \ge m_\eps$, we show that, for every history $h_m\in\H_m(b_1)$, 
        \begin{equation}
            x^{x_1}_{h_m}=\left(b_1,\suffix_{m_\eps}(h_m)\right).
            \label{Equation: Monitor state is the suffix}
        \end{equation}
        Our argument proceeds by induction on $m\ge m_\eps$.
        We first consider the base case, i.e., when $m=m_\eps$.
        Because $x^{x_1}_{h_{m_\eps}}=(b_1,h_{m_\eps})$ and $\suffix_{m_\eps}(h_{m_\eps})=h_{m_\eps}$, we have that \cref{Equation: Monitor state is the suffix} holds.
        We now consider the induction case by assuming that \cref{Equation: Monitor state is the suffix} holds for some $m\ge m_\eps$.
        Consider a history $h_{m+1}=h_m\times(a,s)\in\H_{m+1}(b_1)$ with $h_m\in\H_m(b_1)$.
        By \cref{Equation: Pathwise ABR}, we have that $\suffix_{m_\eps}(h_{m+1})\in\H_{m_\eps}(b_1)$.
        Then,
        \begin{align*}
            x^{x_1}_{h_{m+1}}
                &=\phi_u\left(x^{x_1}_{h_m},a,s\right)
                    &&(\text{def. of }x^{x_1}_{h_{m+1}})\\
                &=\phi_u\left(\left(b_1,\suffix_{m_\eps}(h_m)\right),a,s\right)
                    &&(\text{induction hypothesis})\\
                &=\left(b_1,\suffix_{m_\eps}\left(\suffix_{m_\eps}(h_m)\times(a,s)\right)\right)
                    &&(\text{def. of }\phi_u)\\
                &=\left(b_1,\suffix_{m_\eps}(h_{m+1})\right),
                    &&(\text{def. of }\suffix_{m_\eps})
        \end{align*}
        which concludes the induction.

        By \cref{Equation: Monitor state is the suffix} and $\phi_o$, we have that, for every $m\ge m_\eps$ and history $h_m\in\H_m(b_1)$,
        \begin{equation*}
            \left\|b^{b_1}_{h_m}-\phi_o\left(x^{x_1}_{h_m}\right)\right\|_1
                = \left\|b^{b_1}_{h_m}-b^{b_1}_{\suffix_{m_\eps}(h_m)}\right\|_1
                \le \eps,
        \end{equation*}%
        where the inequality holds by \cref{Equation: Pathwise ABR}.
        Therefore, we deduce that every MPOSG with approximate bounded reachability is monitorable.
\end{proof}

\noindent We prove \Cref{Theorem: Probabilistic Approximate Bounded Reachability is not Monitorable}, i.e., probabilistic approximate bounded reachability does not imply monitorability in general.

\begin{proof}[Proof of \Cref{Theorem: Probabilistic Approximate Bounded Reachability is not Monitorable}]
    Consider the blind MDP  $\Gamma=(\K,\A,p)$ constructed in the proof of \Cref{Theorem: Negative Results on Monitorability}.
    Fix $\lambda\in(0,1)$ and $\nu\in\Delta(\K)$ with $\nu(k)>0$ for every $k\in\K$.
    We define the POMDP $\widehat{\Gamma}=(\widehat{\K},\widehat{\A},\widehat{\S},\widehat{p})$, where
    \begin{itemize}
        \item
            $\widehat{\K}\coloneqq\K$ is the set of states;

        \item
            $\widehat{\A}\coloneqq\A$ is the set of actions;

        \item
            $\widehat{\S}\coloneqq\{\bot\}\sqcup\K$ is the set of signals;

        \item
            $\widehat{p}\colon\widehat{\K}\times\widehat{\A}\to\Delta(\widehat{\K}\times\widehat{\S})$ is the transition function defined by
            \begin{equation*}
                \widehat{p}(k',s\given k,a)\coloneqq
                \begin{cases}
                    (1-\lambda)\,p(k'\given k,a) & \text{if } s=\bot,\\
                    \lambda\,\nu(s)\,\textbf{1}_{\{k'=s\}} & \text{if } s\in\K,
                \end{cases}
            \end{equation*}
            for every $k,k'\in\K$, $a\in\A$, and $s\in\widehat{\S}$.

    \end{itemize}

    \noindent Throughout the proof, a hat marks the objects attached to $\widehat{\Gamma}$, i.e.,  we write $\widehat{\H}_m(b_1)$ for its admissible histories, $\widehat{b}^{b_1}_{\widehat{h}_m}$ for its beliefs, $\widehat{P}(a,s)$ for its transition matrices, $\widehat{T}$ for the corresponding forward product, and $\widehat{\S}^{b_1}_{\eps,n}$ for the sets introduced before \Cref{Definition: Bounded reachable MPOSG}.

    \smallskip\noindent\emph{Probabilistic approximate bounded reachability.}
        Fix $b_1\in\Delta(\K)$ and $\eps>0$, and set $m_\eps\coloneqq 2$.
        Let $m\ge 2$, $\widehat{h}_m\in\widehat{\H}_m(b_1)$, $a\in\A$, and fix $\overline{k}\in\K$.
        We prove that $\overline{k}\in\widehat{\S}^{b_1}_{\eps,2}(\widehat{h}_m,a)$.
        We have that
        \begin{equation*}
            \widehat{p}\left(\overline{k}\given\widehat{b}^{b_1}_{\widehat{h}_m},a\right)
                =\sum_{k,k'\in\K}\widehat{b}^{b_1}_{\widehat{h}_m}(k)\,\widehat{p}\left(k',\overline{k}\given k,a\right)
                =\lambda\,\nu(\overline{k})
                >0.
        \end{equation*}
        Therefore, we get that $\suffix_2(\widehat{h}_{m+1})\in\widehat{\H}_2(b_1)$.
        Because the signal $\overline{k}$ reveals the state $\overline{k}$, 
        \begin{equation*}
            \left\|\widehat{b}^{b_1}_{\widehat{h}_{m+1}}-\widehat{b}^{b_1}_{\suffix_2(\widehat{h}_{m+1})}\right\|_1
                =\left\|\delta_{\overline{k}}-\delta_{\overline{k}}\right\|_1
                =0
                \le\eps .
        \end{equation*}
        We get that $\overline{k}\in\widehat{\S}^{b_1}_{\eps,2}(\widehat{h}_m,a)$.
        Because $\overline{k}$ was arbitrary, we deduce that $\K\subseteq\widehat{\S}^{b_1}_{\eps,2}(\widehat{h}_m,a)$.
        Therefore, 
        \begin{equation*}
            \sum_{s\in\widehat{\S}^{b_1}_{\eps,2}(\widehat{h}_m,a)}\widehat{p}\left(s\given\widehat{b}^{b_1}_{\widehat{h}_m},a\right)
                \ge\sum_{k\in\K}\lambda\,\nu(k)
                =\lambda ,
        \end{equation*}
        which proves that $\widehat{\Gamma}$ has probabilistic approximate bounded reachability.
        
    \smallskip\noindent\emph{Impossibility.}
        Let $b_1\coloneqq\delta_\Left$ be the initial belief used in the proof of \Cref{Theorem: Negative Results on Monitorability}.
        Given $(a_1,\ldots,a_{m-1})\in\A^{m-1}$, let $h_m\coloneqq(a_1,\ldots,a_{m-1})$ be the corresponding history of $\Gamma$ and let
        \begin{equation*}
            \widehat{h}_m\coloneqq(a_1,\bot,a_2,\bot,\ldots,a_{m-1},\bot)
        \end{equation*}
        be the history of $\widehat{\Gamma}$.
        
        We first show that $\widehat{h}_m\in\widehat{\H}_m(b_1)$ and that $\widehat{b}^{b_1}_{\widehat{h}_m}=b^{b_1}_{h_m}$.
        Indeed, by construction, we have that $\widehat{P}(a,\bot)=(1-\lambda)P(a)$ for every $a\in\A$ and thus $\widehat{T}(\widehat{h}_m)=(1-\lambda)^{m-1}T(h_m)$.
        Because $T(h_m)$ is stochastic, we have that $\sum_{k,k'\in\K}b_1(k)\,\widehat{T}_{k,k'}(\widehat{h}_m)=(1-\lambda)^{m-1}>0$.
        Therefore, $\widehat{h}_m\in\widehat{\H}_m(b_1)$ and
        \begin{align*}
            \widehat{b}^{b_1}_{\widehat{h}_m}
                &=\frac{b_1^\top\widehat{T}(\widehat{h}_m)}{\left\|b_1^\top\widehat{T}(\widehat{h}_m)\right\|_1}
                    &&(\text{Bayes' rule})\\
                &=\frac{(1-\lambda)^{m-1}\;b_1^\top T(h_m)}{(1-\lambda)^{m-1}\left\|b_1^\top T(h_m)\right\|_1}
                    &&(\text{by construction})\\
                &=b_1^\top T(h_m)
                    &&(T(h_m)\text{ stochastic})\\
                &=b^{b_1}_{h_m}.
        \end{align*}
        Finally, consider $\eps=1/2$ and let $\widehat{\M}$ be an arbitrary monitor for $\widehat{\Gamma}$ with initial state $x_1$.
        Setting the signal to $\bot$ at every stage turns $\widehat{\M}$ into a monitor for $\Gamma$.
        Therefore, playing the sequence of actions constructed in the proof of \Cref{Theorem: Negative Results on Monitorability} produces an admissible history $\widehat{h}_m$ along which $\widehat{\M}$ fails to track the belief $\widehat{b}^{b_1}_{\widehat{h}_m}=b^{b_1}_{h_m}$ up to $\eps$, which concludes the proof.
\end{proof}

\noindent We prove \Cref{Theorem: Approximate Bounded Reachability is not Robustly Monitorable}, i.e., approximate bounded reachability does not imply robust monitorability in general.

\begin{proof}[Proof of \Cref{Theorem: Approximate Bounded Reachability is not Robustly Monitorable}]
        We construct a blind Markov chain $\Gamma$ with approximate bounded reachability that is not robustly monitorable, i.e., for every $b_1 \in \Delta(\K)$ and $\delta > 0$, there exist a transition function $\widetilde{p}$ with $\left\|P-\widetilde{P}\right\|_\infty\le \delta$ and $m\in \NN^*$ such that
        \[
            \left\|b^{b_1}_{m} - \widetilde{b}^{b_1}_{m}\right\|_1 > \frac{1}{3}.
        \]
        Indeed, consider the blind Markov chain where $\K=\{0,1\}$, $\A=\{a\}$, $\S=\{0\}$, and
        \[
        p(k', 0 \mid k, a) =
        \begin{cases}
            1 & \text{if } k' = k, \\
            0 & \text{if } k' \neq k.
        \end{cases}
        \]
        Note that $\Gamma$ has approximate bounded reachability because $b^{b_1}_{m}(k)=b_1(k)$ for every $m\in \NN^*$ and $k\in \K$.
        For every $b_1 \in \Delta(\K)$ and $\delta\in (0,1)$, assume that $b_1(0) \ge b_1(1)$ without loss of generality. 
        Define the perturbed transition function $\widetilde{p}$ by
        \[
            \widetilde{p}(k',0 \mid k,a) =
            \begin{cases}
                1 - \delta & \text{if } k = 0, k' = 0, \\
                \delta & \text{if } k = 0, k' = 1, \\
                1 & \text{if } k = 1, k' = 1, \\
                0 & \text{if } k = 1, k' = 0. \\
            \end{cases}
        \]
        At stage $m$, the belief becomes $\widetilde{b}_{m}^{b_1}(0)=b_1(0)(1-\delta)^{m-1}$ and $\widetilde{b}_{m}^{b_1}(1)=1-\widetilde{b}_{m}^{b_1}(0)$.
        As $m \to \infty$, we have that $\widetilde{b}^{b_1}_{m}(0) \to 0$.
        Therefore, we can choose $m$ large enough such that
        \[
            \left\|b^{b_1}_{m}-\widetilde{b}^{b_1}_{m}\right\|_1 
                \ge \left|b^{b_1}_{m}(0)- \widetilde{b}^{b_1}_{m}(0)  \right| 
                > \frac{1}{3},
        \]
        which concludes the proof.
\end{proof}


\section*{Conclusion}
    This article presents a systematic study of the dynamic analysis of MPOSGs using an objective-independent framework.
    In particular, we show that blind Markov chains are monitorable, whereas blind MDPs and POMCs are not monitorable in general.
    To address this limitation, we introduce two abstract conditions, namely approximate bounded reachability and probabilistic approximate bounded reachability.
    For the first condition, we show that monitorability holds while robust monitorability breaks in general.
    For the second condition, we show that monitorability fails in general.
    Then, we propose two subclasses of MPOSGs, based on well-studied properties in the literature, and prove that both satisfy our condition and are robustly monitorable.
    Future work on the monitorability of MPOSGs includes considering: $(1)$~private actions and signals, and $(2)$ general infinite sets for states, actions, and signals.

\section*{Declaration on the use of generative AI}
    This project began in 2024, with a preliminary version of the manuscript written by the authors in 2025.
    All scientific ideas, mathematical results, and the original manuscript were developed independently by the authors.
    In 2026, Claude Opus 5.5 (Anthropic) and GPT-6.2 Astra (OpenAI) were used to proofread the manuscript, improve its style, and assist in checking the mathematical proofs.

\bibliography{lipics-v2021-sample-article}

\appendix

\section{Proof of Proposition \ref{Proposition: Support of monitor output}}

\begin{proof}[Proof of \Cref{Proposition: Support of monitor output}]
    Consider an MPOSG $\Gamma$ with initial belief $b_1\in \Delta(\K)$ and assume that $\Gamma$ is monitorable.
    We may assume that $\eps\in (0,1)$ suffices because a monitor that tracks the belief with precision $\eps$ also tracks it with every larger precision.
    By \Cref{Definition: Monitorability}, there exists a monitor $\M$ with initial state $x_1 \in \X$ for $\eps'\coloneqq\eps/(2|\K|)$.
    Fix $h_m\in\H_m(b_1)$ with $m\in\NN^*$ and recall that $\left\|\phi_o\left(x^{x_1}_{h_m}\right)-b^{b_1}_{h_m}\right\|_1\le\eps'$.

    Denote by $\Psi$ the mapping that sets to zero every coordinate smaller than $\eps'$ and renormalizes the result into a probability distribution.
    We replace the output function $\phi_o$ of the monitor by its composition with the mapping $\Psi$.
    
    We first observe that the mapping $\Psi$ is well-defined on $\Delta(\K)$, i.e., every distribution over $\K$ has at least one coordinate not smaller than $\eps'$.
    Indeed, the largest coordinate of a distribution over $\K$ is at least the average of its coordinates, that is, $1/|\K|$.
    Because $\eps'=\eps/(2|\K|)<1/|\K|$, we have that there exists at least one coordinate that survives the truncation.
    We next observe that every coordinate that survives the truncation lies in the support of the belief.
    Indeed, consider $k\in \K$ such that $b^{b_1}_{h_m}(k)=0$.
    Then,
    \begin{align*}
        &\left\|\phi_o\left(x^{x_1}_{h_m}\right)-b^{b_1}_{h_m}\right\|_1\\
            &\qquad=\phi_o\left(x^{x_1}_{h_m}\right)(k)
                +\sum_{k'\ne k}\left|\phi_o\left(x^{x_1}_{h_m}\right)(k')-b^{b_1}_{h_m}(k')\right|
                &&(b^{b_1}_{h_m}(k)=0)\\
            &\qquad\ge\phi_o\left(x^{x_1}_{h_m}\right)(k)
                +\left|\sum_{k'\ne k}\left(\phi_o\left(x^{x_1}_{h_m}\right)(k')-b^{b_1}_{h_m}(k')\right)\right|
                &&(\text{triangle inequality})\\
            &\qquad=\phi_o\left(x^{x_1}_{h_m}\right)(k)
                +\left|\left(1-\phi_o\left(x^{x_1}_{h_m}\right)(k)\right)-1\right|\\
            &\qquad=2\,\phi_o\left(x^{x_1}_{h_m}\right)(k) .
    \end{align*}
    Because $\left\|\phi_o\left(x^{x_1}_{h_m}\right)-b^{b_1}_{h_m}\right\|_1\le\eps'$, we get that $\phi_o\left(x^{x_1}_{h_m}\right)(k)\le\frac{\eps'}{2}<\eps'$.
    By definition of $\Psi$, we have that $\Psi\left(\phi_o\left(x^{x_1}_{h_m}\right)\right)(k)=0$ and thus
    \[
        \supp\left(\Psi\left(\phi_o\left(x^{x_1}_{h_m}\right)\right)\right)\subseteq\supp\left(b^{b_1}_{h_m}\right).
    \]
    Finally, we show that $\left\|\Psi\left(\phi_o\left(x^{x_1}_{h_m}\right)\right)-b^{b_1}_{h_m}\right\|_1\le\eps$.
    Because there exists $k\in\K$ such that $\phi_o\left(x^{x_1}_{h_m}\right)(k)\ge\eps'$, we have that $\phi_o\left(x^{x_1}_{h_m}\right)(k')<\eps'$ for at most $|\K|-1$ coordinates $k'\in\K$.
    Therefore, 
    \begin{align*}
        &\left\|\Psi\left(\phi_o\left(x^{x_1}_{h_m}\right)\right)-b^{b_1}_{h_m}\right\|_1\\
            &\quad\le\left\|\Psi\left(\phi_o\left(x^{x_1}_{h_m}\right)\right)-\phi_o\left(x^{x_1}_{h_m}\right)\right\|_1
                +\left\|\phi_o\left(x^{x_1}_{h_m}\right)-b^{b_1}_{h_m}\right\|_1
                &&(\text{triangle inequality})\\
            &\quad\le\sum_{k\in\K}\left|\Psi\left(\phi_o\left(x^{x_1}_{h_m}\right)\right)(k)-\phi_o\left(x^{x_1}_{h_m}\right)(k)\right|+\eps'
                &&(\text{def. of }\M)\\
            &\quad=\sum_{k\in\K\colon\phi_o\left(x^{x_1}_{h_m}\right)(k)<\eps'}
                \phi_o\left(x^{x_1}_{h_m}\right)(k)\\
            &\qquad+\sum_{k\in\K\colon\phi_o\left(x^{x_1}_{h_m}\right)(k)\ge\eps'}
                \left(\Psi\left(\phi_o\left(x^{x_1}_{h_m}\right)\right)(k)-\phi_o\left(x^{x_1}_{h_m}\right)(k)\right)+\eps'
                &&(\text{def. of }\Psi)\\
            &\quad=\sum_{k\in\K\colon\phi_o\left(x^{x_1}_{h_m}\right)(k)<\eps'}
                \phi_o\left(x^{x_1}_{h_m}\right)(k)\\
            &\qquad+1-\sum_{k\in\K\colon\phi_o\left(x^{x_1}_{h_m}\right)(k)\ge\eps'}
                \phi_o\left(x^{x_1}_{h_m}\right)(k)+\eps'
                &&(\text{def. of }\Psi)\\
            &\quad=2\sum_{k\in\K\colon\phi_o\left(x^{x_1}_{h_m}\right)(k)<\eps'}
                \phi_o\left(x^{x_1}_{h_m}\right)(k)+\eps'
                &&(\phi_o\left(x^{x_1}_{h_m}\right)\in\Delta(\K))\\
            &\quad\le2\left(|\K|-1\right)\eps'+\eps'\\
            &\quad=\left(2|\K|-1\right)\eps'\\
            &\quad<2|\K|\eps'\\
            &\quad=\eps,
                &&(\text{def. of }\eps')
    \end{align*}
    which shows that the new monitor tracks the belief with precision $\eps$ and has its output support contained in the support of the belief.
\end{proof}

\section{Proofs of Sufficient Conditions}
\label{Section: Sufficient Conditions}

We prove \Cref{Theorem: Ergodic implies ABR and robust monitorability}, i.e., ergodic MBSGs have approximate bounded reachability and are robustly monitorable.

\begin{proof}[Proof of \Cref{Theorem: Ergodic implies ABR and robust monitorability}]

    Consider an ergodic MBSG $\Gamma$ with initial belief $b_1\in \Delta(\K)$ and $\eps > 0$.
    By ergodicity, there exists $m_\eps\in \NN^*$ such that, for every $m \ge m_\eps$ and $h_{m}\in \H_m$, 
    \begin{equation}
        \tau_e\left(T(h_m)\right)
            \le \eps/2.
            \label{Equation: inequality for ergodicity}
    \end{equation}
    We prove each property in turn.

    \smallskip\noindent\emph{Approximate bounded reachability.}
        By \cite[Lemma 4.3, p. 139]{seneta2006non}, we first observe that, for every stochastic matrix $P$,
        \[
        \tau_e(P)=\frac12\max_{i,j\in \mathcal{K}}\sum_{k\in \mathcal{K}} \left|P_{ik}-P_{jk}\right|=\sup_{\substack{\|\delta\|_1=1\\
        \delta^\top \mathbf{1}=0}}\left\|\delta^\top P\right\|_1
        .
        \]
        Taking $\delta^\top=(b_1-b_1')^\top/\left(\left\|b_1-b_1'\right\|_1\right)$ with $b_1, b_1'\in \Delta(\K)$, we obtain that
        \begin{equation}
            \left\|(b_1-b_1')^\top T(h_m)\right\|_1\leq \tau_e(T(h_m))\|b_1-b_1'\|_1\leq 2\tau_e\left(T\left(h_m\right)\right).\label{equation: inequ coeff ergodic}
        \end{equation}
        Therefore, we have that, for every $b_1'\in \Delta(\K)$ and $h_{m}\in \H_m$ with $m \ge m_\eps$,
        \begin{align}
            \left\|b^{b_1}_{h_m}-b^{b_1'}_{h_m}\right\|_1
                &= \left\|b_1^\top T(h_m) - b_1'^\top T(h_m) \right\|_1 
                    &&\text{(blind updates)}\nonumber\\
                &= \sum_{k'\in \K}\left|\sum_{k\in \K} b_1(k)T_{k,k'}(h_m) - \sum_{k\in \K} b_1'(k)T_{k,k'}(h_m)\right|
                    &&\text{(def. $\|\cdot\|_1$)}\nonumber\\
                &\le 2 \tau_e\left(T(h_m)\right)
                    &&\text{(eq. \eqref{equation: inequ coeff ergodic})}\nonumber\\
                &\le \eps.\label{Equation: bounding difference in beliefs for ergodicity}
                    &&\text{$\left(m \ge m_\eps\right)$}
        \end{align}
        Because histories are simply sequences of action profiles, we have that every history is admissible from every initial belief.
        Therefore, for every $h_m\in \H_m$ with $m\ge m_\eps$, we have that $\suffix_{m_\eps}(h_m)\in \H_{m_\eps}$.
        We obtain that, for every $\eps>0$, there exists $m_\eps\in \NN^*$ such that, for every $h_m\in \H_m$ with $m\geq m_\eps$,
        \begin{align}
            \left\|b^{b_1}_{h_m}-b^{b_1}_{\suffix_{m_\eps}(h_m)}\right\|_1
            &= \left\|b^{\overline{b}}_{\suffix_{m_\eps}(h_m)} -b^{b_1}_{\suffix_{m_\eps}(h_m)}\right\|_1
                &&\text{(def. $\overline{b}$)}\nonumber\\
            &\le \eps,\label{Equation: bounding difference with suffix for ergodicity}
                &&\text{(\cref{Equation: bounding difference in beliefs for ergodicity})}
        \end{align}
        where $\overline{b}$ is the belief obtained from $b_1$ after observing the first $(m-m_\eps)$ action profiles from $h_m$.
        Consider $h_m\in\H_m$ with $m\ge m_\eps$ and $a\in\A$. 
        Denote by $s$ the unique signal such that $p\left(s\givenm b^{b_1}_{h_m},a\right)=1$.
        By \cref{Equation: bounding difference with suffix for ergodicity}, we have that $s\in\S^{b_1}_{\eps,m_\eps}(h_m,a)$.
        Therefore, 
        \begin{equation*}
            \sum_{s'\in\S^{b_1}_{\eps,m_\eps}(h_m,a)}p\left(s'\givenm b^{b_1}_{h_m},a\right)
                =p\left(s\givenm b^{b_1}_{h_m},a\right)
                =1,
        \end{equation*}
        which proves that ergodic MBSGs have approximate bounded reachability.

    \smallskip\noindent\emph{Robust monitorability.}
        Fix $\delta \in \left(0,\dfrac{\eps}{|\K|^3 m_\eps}\right]$.
        Consider $\widetilde{p} \colon \K \times \A \to \Delta(\K)$ such that
        \[
            \max_{a \in \A} \left\| P(a) - \widetilde{P}(a) \right\|_\infty \le \delta.
        \]
        By \Cref{Theorem: Positive Results on Monitorability}, $\Gamma$ is monitorable.
        Consider the monitor of $\Gamma$ with initial belief $b_1\in \Delta(\K)$.
        We show that, for every $h_{m}\in \H_m$ with $m\in \NN^*$,
        \[
            \left\|\phi_o\left(x_{h_m}^{x_1}\right) - \widetilde{b}_{h_m}^{b_1}\right\|_1 \le 7 \eps,
        \]
        where $\widetilde{b}^{b_1}_{h_m}$ is the belief corresponding to the transition $\widetilde{p}$.
        For every $h_m\in \H_m$ with $m\in \NN^*$, and $t\in [1\until m-1]$, define 
        \[
            M_t\coloneqq P(a_1)\cdots P(a_t)\widetilde{P}(a_{t+1})\cdots\widetilde{P}(a_{m-1})
        \]
        with $M_0 \coloneqq \widetilde P(a_1)\cdots \widetilde P(a_{m-1})=\widetilde T(h_m)$ and $M_{m-1} \coloneqq P(a_1)\cdots P(a_{m-1})=T(h_m)$.
        We have that, for every $t \in [1 \until m-1]$, 
        \begin{align*}
            &M_t-M_{t-1}\\
                &\qquad=
                P(a_1)\cdots P(a_t)\,
                \widetilde P(a_{t+1})\cdots \widetilde P(a_{m-1}) 
                -
                P(a_1)\cdots P(a_{t-1})\,
                \widetilde P(a_t)\widetilde P(a_{t+1})\cdots \widetilde P(a_{m-1}) \\
                &\qquad=
                \bigl(P(a_1)\cdots P(a_{t-1})\bigr)
                \bigl(P(a_t)-\widetilde P(a_t)\bigr)
                \bigl(\widetilde P(a_{t+1})\cdots \widetilde P(a_{m-1})\bigr).
        \end{align*}
        We obtain that, for every $h_m\in \H_m$ with $m \in \NN^*$,
        \begin{align*}
            &T(h_m)-\widetilde{T} (h_m)\\
                &\quad= M_{m-1}-M_0\\
                &\quad= \sum_{t=1}^{m-1} \bigl(M_t-M_{t-1}\bigr)\\
                &\quad= \sum_{t=1}^{m-1}
                    \left(P(a_1)\cdots P(a_{t-1})\right)
                    \left(P(a_t)-\widetilde{P} (a_t)\right)
                    \left(\widetilde{P} (a_{t+1})\cdots \widetilde{P} (a_{m-1})\right),
                    &\text{(telescopic sum)}
        \end{align*}
        where $T(h_1) - \widetilde{T}(h_1) = 0$.
        Therefore, we deduce that, for every $h_m\in \H_m$ with $m\in \NN^*$, 
        \begin{align*}
            &\left\|T(h_m)-\widetilde{T} (h_m)\right\|_\infty \\
            &\quad\le |\K|^2\sum_{t=1}^{m-1}
            \left\|P(a_1)\cdots P(a_{t-1})\right\|_\infty\,
            \left\|P(a_t)-\widetilde{P} (a_t)\right\|_\infty\\
            &\qquad\qquad\cdot\left\|\widetilde{P} (a_{t+1})\cdots \widetilde{P} (a_{m-1})\right\|_\infty
                &&\text{(prop. of $\|\cdot\|_\infty$)} \\
            &\quad\le |\K|^2\sum_{t=1}^{m-1}\left\|P(a_t)-\widetilde{P} (a_t)\right\|_\infty
                &&\text{(stochastic matrix)} \\
            &\quad\le m\delta|\K|^2.
                &&\text{(assumption)} 
        \end{align*}
        In conclusion, we obtain that, for every $h_m\in \H_m$ with $m \in \NN^*$,
        \begin{equation}
            \label{Equation: Additive bound}
                \left\|T(h_m)-\widetilde{T}(h_m)\right\|_\infty\le m\delta |\K|^2 .
        \end{equation}    
        Moreover, we have that, for every stochastic matrix $P, \widetilde{P} \in \RR^{|\K| \times |\K|}$,
        \begin{align*}
            &\left|\tau_e(P)-\tau_e(\widetilde P)\right|\\
            &\qquad= \dfrac{1}{2}\left|\max_{s,t\in \K}\sum_{k\in\K} \left|P_{s,k} - P_{t,k}\right|
                - \max_{s,t\in \K}\sum_{k\in\K} \left|\widetilde{P}_{s,k} - \widetilde{P}_{t,k}\right| \right| 
                &&\text{(def. $\tau_e$)}\\
            &\qquad\le \dfrac{1}{2}\max_{s,t\in \K}\left|\sum_{k\in\K} \left|P_{s,k} - P_{t,k}\right| - \left|\widetilde{P}_{s,k} - \widetilde{P}_{t,k}\right| \right|
                &&\text{(max is $1$-Lipschitz)}\\
            &\qquad\le \dfrac{1}{2}\max_{s,t\in \K} \sum_{k\in\K} \left| \left|P_{s,k} - P_{t,k}\right| - \left|\widetilde{P}_{s,k} - \widetilde{P}_{t,k}\right| \right|
                &&\text{(sign alignment)}\\
            &\qquad\le \dfrac{1}{2} \max_{s,t\in \K}\sum_{k\in\K} \left|\left(P_{s,k} - P_{t,k}\right) - \left(\widetilde{P}_{s,k} - \widetilde{P}_{t,k}\right) \right| 
                &&\text{(sign alignment)}\\
            &\qquad\le \dfrac{1}{2} \max_{s,t\in \K}\sum_{k\in\K}  \left|P_{s,k} - \widetilde{P}_{s,k}\right| + \left|P_{t,k} - \widetilde{P}_{t,k}\right| 
                &&\text{(triangle inequality)}\\
            &\qquad\le \frac12 \left( \max_{s\in \K} \sum_{k\in \K} \left|P_{s,k} - \widetilde{P}_{s,k}\right| + \max_{t\in \K} \sum_{k\in \K} \left|P_{t,k} - \widetilde{P}_{t,k}\right| \right) 
                &&\text{(rearranging)}\\
            &\qquad\leq |\K| \left\|P-\widetilde P\right\|_\infty.
                &&\text{$\left(\text{def. }\|\cdot\|_\infty\right)$}
        \end{align*}
        Therefore, for every $h_{m_\eps} \in \H_{m_\eps}$,
        \begin{align}
            \left|\tau_e\left(T(h_{m_\eps})\right)-\tau_e\left(\widetilde{T}(h_{m_\eps})\right)\right| 
                &\le |\K| \left\|T(h_{m_\eps}) - \widetilde T(h_{m_\eps})\right\|_\infty \nonumber\\
                &\le m_\eps \delta |\K|^3 \nonumber\\
                &\le \eps.\label{Equation: difference between coefficient of ergodicity}
        \end{align}
        Similarly to \Cref{Equation: bounding difference in beliefs for ergodicity}, we have that, for every $b_1, b_1' \in \Delta(\K)$ and history $h_m\in \H_m$ with $m\ge m_\eps$, 
        \begin{align}
            &\left\|\widetilde{b}^{b_1}_{h_m} - \widetilde{b}^{b_1'}_{h_m}\right\|_1\nonumber\\
                &\quad= \left\|b_1^\top \widetilde{T}(h_m) - b_1'^\top \widetilde{T}(h_m) \right\|_1 
                    &&\text{(blind updates)}\nonumber\\
                &\quad= \sum_{k'\in \K}\left|\sum_{k\in \K} b_1(k) \widetilde{T}_{k,k'}(h_m) - \sum_{k\in \K} b_1'(k) \widetilde{T}_{k,k'}(h_m)\right|
                    &&\text{(def. $\|\cdot\|_1$)}\nonumber\\
                &\quad\le 2 \tau_e\left( \widetilde{T}(h_m) \right)
                    &&\text{(def. $\tau_e$)}\nonumber\\
                &\quad\le 2 \tau_e\left( \widetilde{T}(h_{m_\eps}) \right)
                    &&\text{(submultiplicativity)}\nonumber\\
                &\quad\le 4 \eps.\label{Equation: perturbed bounding difference in beliefs for ergodicity}
                    &&\text{(\cref{Equation: inequality for ergodicity} and \cref{Equation: difference between coefficient of ergodicity})}
        \end{align}
        We show that $\left\|b^{b_1}_{h_m}-\widetilde{b}^{b_1}_{h_m}\right\|_1 \in \mathcal{O}(\eps)$ uniformly in $h_m$ as follows.
        By \Cref{Equation: Additive bound}, for every $h_m \in \H_m$ with $m\le m_\eps$,
        \begin{align}
            \left\|b^{b_1}_{h_m}-\widetilde{b}^{b_1}_{h_m}\right\|_1
                &=\left\|b_1^\top T(h_m)-b_1^\top\widetilde{T}(h_m)\right\|_1 \nonumber\\
                &\le |\K| \left\|T(h_m)-\widetilde{T}(h_m)\right\|_\infty \nonumber\\
                &\le |\K|^3 m_\eps\delta\nonumber\\
                &\le \eps. \label{Equation: Follow recall}
        \end{align}
        For every $h_m \in \H_m$ with $m > m_\eps$,
        \begin{align}
            &\left\|b^{b_1}_{h_m}-\widetilde{b}^{b_1}_{h_m}\right\|_1 \nonumber\\
            &\quad\le 
                \left\|b^{b_1}_{h_m}-b^{b_1}_{\suffix_{m_\eps}(h_m)}\right\|_1
                +\left\|\widetilde{b}^{b_1}_{h_m}-\widetilde{b}^{b_1}_{\suffix_{m_\eps}(h_m)}\right\|_1
                \nonumber\\
                &\qquad\qquad
                +\left\|b^{b_1}_{\suffix_{m_\eps}(h_m)}-\widetilde{b}^{b_1}_{\suffix_{m_\eps}(h_m)}\right\|_1
                    &&\text{(triangle inequality)} \nonumber\\
            &\quad\le \eps
                +\left\|\widetilde{b}^{b_1}_{h_m}-\widetilde{b}^{b_1}_{\suffix_{m_\eps}(h_m)}\right\|_1+\left\|b^{b_1}_{\suffix_{m_\eps}(h_m)}-\widetilde{b}^{b_1}_{\suffix_{m_\eps}(h_m)}\right\|_1
                    &&\text{(app. bounded reach.)} \nonumber\\
            &\quad\le 2 \eps + \left\|\widetilde{b}^{b_1}_{h_m}-\widetilde{b}^{b_1}_{\suffix_{m_\eps}(h_m)}\right\|_1
                &&\text{(\cref{Equation: Follow recall})} \nonumber\\
            &\quad= 2\eps+\left\|\widetilde{b}^{\overline{b}}_{\suffix_{m_\eps}(h_m)}-\widetilde{b}^{b_1}_{\suffix_{m_\eps}(h_m)}\right\|_1
                &&\text{(def. $\overline{b}$)} \nonumber\\
            &\quad\le 6 \eps,
                &&\text{(\cref{Equation: perturbed bounding difference in beliefs for ergodicity})} \label{Equation: Preturbed belief are close}
        \end{align}
        where $\overline{b}$ is the belief obtained from $b_1$ after playing the first $(m-m_\eps)$ stages of $h_m$ under $\widetilde{p}$.\\
        
        By \Cref{Theorem: Positive Results on Monitorability}, every ergodic MBS is monitorable.
        Therefore, consider the corresponding monitor $\M$ and $x_1\in \X$.
        Then, for every $h_{m}\in \H_m$ with $m\in \NN^*$,
        \begin{align*}
            \left\|\phi_o\left(x_{h_m}^{x_1}\right) - \widetilde{b}_{h_m}^{b_1}\right\|_1
                &\le \left\|\phi_o\left(x_{h_m}^{x_1}\right) - b_{h_m}^{b_1}\right\|_1
                + \left\|b_{h_m}^{b_1} - \widetilde{b}_{h_m}^{b_1}\right\|_1
                    &&\text{(triangle inequality)}\\
                &\le \eps + \left\|b_{h_m}^{b_1} - \widetilde{b}_{h_m}^{b_1}\right\|_1
                    &&\text{(monitorability)}\\
                &\le 7 \eps,
                    &&\text{(\cref{Equation: Preturbed belief are close})}
        \end{align*}
        which concludes the proof.
\end{proof}

We prove \Cref{Theorem: Primitive implies ABR and robust monitorability}, i.e., primitivity implies approximate bounded reachability in MPOSGs and robust monitorability.

\begin{proof}[Proof of \Cref{Theorem: Primitive implies ABR and robust monitorability}]

    Consider a primitive MPOSG $\Gamma$ with initial belief $b_1 \in \Delta(\K)$ and $\eps \in (0, 1)$.
    By primitivity, there exists $m_\eps\in \NN^*$ such that, for every $m \ge m_\eps$ and $h_{m}\in \H_m$, 
    \begin{equation}
        \tau_p\left(T(h_m)\right)
            \le \eps/2.
            \label{Equation: inequality for primitivity}
    \end{equation}
    We prove each property in turn.
    
    \smallskip\noindent\emph{Approximate bounded reachability.}
        For approximate bounded reachability, as we did for ergodic MBSGs, we first prove that, for every $b_1' \in \Delta(\K)$ and $h_{m_\eps}\in \H_{m_\eps}$,
        \begin{align}
            \left\|b^{b_1'}_{h_{m_\eps}} - b^{b_1}_{h_{m_\eps}} \right\|_1
                &\le 2\tau_p\left(T(h_{m_\eps}) \right) .
                \label{Equation: Relate norm and Birkhoff original}
        \end{align}    
        Note that, as opposed to the blind case, belief updates are no longer linear. 
        This is not a problem for our goal because the normalization depends on $h_{m_\eps}$ and the same normalization is used in both terms $b^{b_1'}_{h_{m_\eps}}$ and $b^{b_1}_{h_{m_\eps}}$.
        To deal with this normalization, we introduce the Hilbert projective distance.
        Given two vectors $b, b' \in (0, \infty)^{|\K|}$ with all strictly positive coordinates, the Hilbert projective distance is defined by
        \begin{align*}
            d_H(b', b)
                \coloneqq \ln\left[\dfrac{\max_{k\in \K}(b'(k) / b(k))}{\min_{k\in \K}(b'(k) / b(k))}\right]
                = \max_{k,k'\in \K} \ln\left(\dfrac{b'(k) b(k')}{b'(k') b(k)}\right).
        \end{align*}
        Note that, by primitivity, for every $h_{m_\eps}\in \H_{m_\eps}$ we have that $\tau_p(T(h_{m_\eps})) \le \eps$, and therefore $T(h_{m_\eps}) > 0$, so, for every $b_1' \in \Delta(\K)$, $b_{h_{m_\eps}}^{b_1'}$ has full support. 
        Therefore, by~\cite[Proposition 7]{reeb2011hilbert},
        \begin{align}
            \left\|b_{h_{m_\eps}}^{b_1'} - b_{h_{m_\eps}}^{b_1}\right\|_1
                &\le 2\tanh\left[ \dfrac{d_H\left(b_{h_{m_\eps}}^{b_1'}, b_{h_{m_\eps}}^{b_1}\right)}{4} \right].
                \label{Equation: Distance as tanh}
        \end{align}
        
        Recall that, for every matrix $P$ in which all entries are strictly positive, 
        \begin{align*}
            \tau_p(P)
                \coloneqq \frac
                    {1-[\psi(P)]^{1/2}}
                    {1+[\psi(P)]^{1/2}}
                =\tanh \left[ \dfrac{1} {4} \log \left( \dfrac{1} {\psi(P)} \right) \right],
        \end{align*}
        where 
        \begin{align*}
            \psi(P) \coloneqq \min_{ k, \overline{k} ,k' ,k'' \in \K } 
                \frac
                {P_{ k , k' } P_{ \overline{k} , k'' } }
                {P_{\overline{k},k'} P_{k,k''}}.
        \end{align*}
        We first observe a simple symmetry property of the following ratios that will be used below.
        For every $k,k',i,j\in\K$, define
        \[
            R_{k,k',i,j}
            \coloneqq
            \frac{T_{k,i}(h_{m_\eps})\,T_{k',j}(h_{m_\eps})}
                {T_{k',i}(h_{m_\eps})\,T_{k,j}(h_{m_\eps})}.
        \]
        Exchanging $k$ and $k'$ gives $R_{k',k,i,j}=R_{k,k',i,j}^{-1}$.
        The family $\left\{\ln (R_{k,k',i,j}):\; k,k',i,j\in\K\right\}$ is thus symmetric with respect to sign.
        Consequently,
        \[
            \max_{k,k',i,j\in\K}\ln (R_{k,k',i,j})
            =
            -\min_{k,k',i,j\in\K}\ln (R_{k,k',i,j}).
        \]
        We obtain that
        \begin{align}
            d_H\left(b_{h_{m_\eps}}^{b_1'}, b_{h_{m_\eps}}^{b_1}\right)
                &= d_H \left(b_1'^\top T(h_{m_\eps}), b_1^\top T(h_{m_\eps})\right) 
                    &&\text{(invariance of $d_H$)} \nonumber\\
                &= \max_{k,k'\in \K} \ln\left(\dfrac{b_1'^\top T(h_{m_\eps})(k) \; b_1^\top T(h_{m_\eps})(k')}{b_1'^\top T(h_{m_\eps})(k') \; b_1^\top T(h_{m_\eps})(k)}\right)
                    &&\text{(def. $d_H$)} \nonumber\\
                &\le \max_{k,k', i, j \in \K} \ln\left(\dfrac{T_{k, i}(h_{m_\eps}) \; T_{k', j}(h_{m_\eps})}{T_{k', i}(h_{m_\eps}) \; T_{k, j}(h_{m_\eps})}\right) 
                    &&\text{(monotonicity)} \nonumber\\
                &= - \min_{k,k', i, j \in \K} \ln\left(\dfrac{T_{k, i}(h_{m_\eps}) \; T_{k', j}(h_{m_\eps})}{T_{k', i}(h_{m_\eps}) \; T_{k, j}(h_{m_\eps})}\right) 
                    &&\text{(symmetry)} \nonumber\\
                &= - \ln\left( \min_{k,k', i, j \in \K} \dfrac{T_{k, i}(h_{m_\eps}) \; T_{k', j}(h_{m_\eps})}{T_{k', i}(h_{m_\eps}) \; T_{k, j}(h_{m_\eps})}\right) 
                    &&\text{(monotonicity)} \nonumber\\
                &= - \ln\left( \psi\left(T\left(h_{m_\eps}\right)\right) \right)
                    &&\text{(def. $\psi$)} \nonumber
        \end{align}
        By definition of $\tau_p$, we obtain that
        \begin{equation}
            d_H\left(b_{h_{m_\eps}}^{b_1'}, b_{h_{m_\eps}}^{b_1}\right)
                \leq 2\ln\left(\dfrac{1+\tau_p(T(h_{m_\eps}))}{1-\tau_p(T(h_{m_\eps}))}\right),
                \label{Equation: Relation tauB and T}
        \end{equation}
        where the last inequality holds by~\cite[Theorem 3.2, p. 86]{seneta2006non}.
        In conclusion, we obtain that,
        \begin{align*}
            \left\|b_{h_{m_\eps}}^{b_1'} - b_{h_{m_\eps}}^{b_1}\right\|_1
                &\le 2\tanh\left(\dfrac{d_H\left(b_{h_{m_\eps}}^{b_1'},b_{h_{m_\eps}}^{b_1}\right)}{4}\right)
                    &&\text{(\cref{Equation: Distance as tanh})}\\
                &\le 2\tanh\left(\dfrac{1}{2}\ln\left(\dfrac{1+\tau_p(T(h_{m_\eps}))}{1-\tau_p(T(h_{m_\eps}))}\right)\right)
                    &&\text{(\cref{Equation: Relation tauB and T})} \\
                &= 2\tau_p\left(T\left(h_{m_\eps}\right)\right).
                    &&\text{$\left(\tanh(x)\coloneq\dfrac{e^{2x}-1}{e^{2x}+1}\right)$}
        \end{align*}

        \Cref{Equation: Relate norm and Birkhoff original} implies approximate bounded reachability because, by primitivity, for every $m\ge m_\eps$ and history $h_m\in \H_m(b_1)$, we have that $\suffix_{m_\eps}(h_m) \in \H_{m_\eps}(b_1)$ and
        \begin{align}
            \left\|b^{b_1}_{h_m}-b^{b_1}_{\suffix_{m_\eps}(h_m)}\right\|_1 
                = \left\|b^{\overline{b}}_{\suffix_{m_\eps}(h_m)}-b^{b_1}_{\suffix_{m_\eps}(h_m)}\right\|_1
                \le 2\tau_p\left(T(\suffix_{m_\eps}(h_m))\right)
                \le \eps , \label{Equation: Difference history and suffix for primitive}
        \end{align}
        where $\overline{b}$ is the belief after playing the first $(m-m_\eps)$ stages of $h_m$ and starting from $b_1$.
        
        Consider a history $h_m\in\H_m(b_1)$ with $m\ge m_\eps$ and an action profile $a\in\A$.
        We prove that every signal with positive probability belongs to $\S^{b_1}_{\eps,m_\eps}(h_m,a)$ such that
        \begin{equation*}
            \sum_{s\in\S^{b_1}_{\eps,m_\eps}(h_m,a)}p\left(s\givenm b^{b_1}_{h_m},a\right)
                =\sum_{s\in\S}p\left(s\givenm b^{b_1}_{h_m},a\right)
                =1.
        \end{equation*}
        Consider a signal $s\in\S$ with $p\left(s\givenm b^{b_1}_{h_m},a\right)>0$.
        We first observe that $h_m\times(a,s)\in\H_{m+1}(b_1)$ because
        \begin{align*}
            &\sum_{k,k'\in\K}b_1(k)\,T_{k,k'}\left(h_m\times(a,s)\right)\\
                &\qquad=p\left(s\givenm b^{b_1}_{h_m},a\right)\sum_{k,k'\in\K}b_1(k)\,T_{k,k'}(h_m)
                    &&\text{(def. $b^{b_1}_{h_m}$)}\\
                &\qquad>0.
                    &&\text{(choice of $s$ and $h_m\in\H_m(b_1)$)}
        \end{align*}
        By \cref{Equation: Difference history and suffix for primitive}, we have that $\suffix_{m_\eps}\bigl(h_m\times(a,s)\bigr)\in\H_{m_\eps}(b_1)$ and
        \begin{equation*}
            \left\|b^{b_1}_{h_m\times(a,s)}-b^{b_1}_{\suffix_{m_\eps}(h_m\times(a,s))}\right\|_1
                \le\eps.
        \end{equation*}
        By definition of $\S^{b_1}_{\eps,m_\eps}(h_m,a)$, we get that $s\in\S^{b_1}_{\eps,m_\eps}(h_m,a)$, which proves that primitive MPOSGs have approximate bounded reachability.
    
    \smallskip\noindent\emph{Robustly monitorable.}
        Consider $\delta > 0$ that will be fixed later and $\widetilde{p} \colon \K \times \A \to \Delta(\K\times \S)$ such that
        \[
        \max_{(a, s)\in \A \times \S} \left\| P(a, s) - \widetilde{P}(a, s) \right\|_\infty \le \delta.
        \]
        By \Cref{Theorem: Positive Results on Monitorability}, $\Gamma$ is monitorable.
        Consider the monitor of $\Gamma$ with initial belief $b_1$.
        We show that, for every $h_{m}\in \H_m(b_1)$ with $m\in \NN^*$,
        \[
        \left\|\phi_o\left(x_{h_m}^{x_1}\right) - \widetilde{b}_{h_m}^{b_1}\right\|_1 \le 5 \eps,
        \]
        where $\widetilde{b}^{b_1}_{h_m}$ is the belief corresponding to the transition $\widetilde{p}$.

        As in the proof of \Cref{Equation: Additive bound}, we have that, for every $h_m\in \H_m$ with $m \in \NN^*$, 
        \begin{equation}
            \label{Equation: Additive bound for primitivity}
                \left\|T(h_m) - \widetilde{T}(h_m)\right\|_\infty \le |\K|^2 m \delta.
        \end{equation}    
        Because when considering signals we have to deal with ratios instead of differences, recall that all coordinates of $T(h_{m_\eps})$ are strictly positive for every $h_{m_\eps} \in \H_{m_\eps}$ with $m_\eps \in \NN^*$.
        Letting 
        \[
            \rho\coloneqq\min\limits_{h_{m_\eps}\in \H_{m_\eps}}\min\limits_{k,k'\in \K} T_{k,k'}(h_{m_\eps})>0 \quad\text{ and }\quad\eta\coloneqq\dfrac{|\K|^2m_\eps\delta}{\rho},
        \]
        we have that, for every $h_{m_\eps} \in \H_{m_\eps}$ and $k, k'\in \K$,
        \[
            1 - \eta
                \le \dfrac{\widetilde{T}_{k,k'}(h_{m_\eps}) }{ T_{k,k'}(h_{m_\eps}) } 
                \le 1 + \eta.
        \]
        In particular, for every $h_{m_\eps} \in \H_{m_\eps}$ and $k, k', \overline{k}, \widetilde{k} \in \K$,
        \[
            \left(\dfrac{1-\eta}{1+\eta}\right)^2
                \le \left[ 
                    \dfrac{T_{k,k'}(h_{m_\eps}) T_{\overline{k},\widetilde{k}}(h_{m_\eps})}
                    {T_{\overline{k},k'}(h_{m_\eps}) T_{k,\widetilde{k}}(h_{m_\eps})}
                    \right] \bigg/ \left[ 
                    \dfrac{\widetilde{T}_{k,k'}(h_{m_\eps}) \widetilde{T}_{\overline{k},\widetilde{k}}(h_{m_\eps})}
                    {\widetilde{T}_{\overline{k},k'}(h_{m_\eps}) \widetilde{T}_{k,\widetilde{k}}(h_{m_\eps})}
                    \right]
                \le \left(\dfrac{1+\eta}{1-\eta}\right)^2,
        \]
        and we get that
        \begin{equation}
            \left(\dfrac{1-\eta}{1+\eta}\right)^2 
            \le \frac{ \psi \left(T(h_{m_\eps})\right) }{ \psi\left(\widetilde{T}(h_{m_\eps})\right) }
            \le \left(\dfrac{1+\eta}{1-\eta}\right)^2 ,\label{Equation: Ratio of phi}
        \end{equation}
        which allows us to control the variation in the coefficient of primitivity as follows.
        \begin{align*}
            &\left|\tau_p(T(h_{m_\eps}))-\tau_p(\widetilde{T}(h_{m_\eps}))\right|\\
                &\quad=\left|\tanh\left(\dfrac{1}{4}\log\left(\dfrac{1}{\psi(T(h_{m_\eps}))}\right)\right)-\tanh\left(\dfrac{1}{4}\log\left(\dfrac{1}{\psi\left(\widetilde{T}(h_{m_\eps})\right)}\right)\right)\right|
                    &&\text{(def. $\tau_p$)}\\
                &\quad\le \dfrac{1}{4}\left|\log\left(\psi\left(T(h_{m_\eps})\right)\right) - \log\left(\psi\left(\widetilde{T}(h_{m_\eps})\right)\right)\right|
                    &&\text{(tanh is $1$-Lipschitz)}\\
                &\quad\le \dfrac{1}{4}\left|\log\left( \frac{ \psi\left(T(h_{m_\eps})\right) }{ \psi\left(\widetilde{T}(h_{m_\eps})\right) } \right) \right|
                    &&\text{(rearranging)}\\
                &\quad\le \frac{1}{2} \log\left(\dfrac{1+\eta}{1-\eta}\right).
                    &&\text{(eq. \ref{Equation: Ratio of phi})}
        \end{align*}
        Recalling that $\eta = \dfrac{|\K|^2 m_\eps\delta}{\rho}$, we have that, for $\delta \le \dfrac{\rho}{|\K|^2 m_\eps} \dfrac{e^{ \eps} - 1}{e^{ \eps} + 1}$,
        \begin{equation}
            \left|\tau_p\left(T\left(h_{m_\eps}\right)\right)-\tau_p\left(\widetilde{T}\left(h_{m_\eps}\right)\right)\right|
                \le \eps/2.\label{Equation: Birkhoff coefficient are epsilon close}
        \end{equation}
        With this, we can bound the difference in beliefs between the perturbed and unperturbed system by choosing $\delta$ small enough.
        Formally, we claim that, for every $h_m \in \H_m(b_1)$ with $m \in \NN^*$,
        \[
            \left\|b^{b_1}_{h_m} - \widetilde{b}^{b_1}_{h_m}\right\|_1 \le 4 \eps ,
        \]
        which would imply the result by monitorability.
        Indeed, defining $\mu\coloneqq \min\limits_{h_{m}\in \bigcup_{m=1}^{m_\eps}\H_m(b_1)}b_1^\top T(h_{m})\textbf{1}$, we have that
        \begin{align*}
            &\left\|b^{b_1}_{h_m} - \widetilde{b}^{b_1}_{h_m}\right\|_1\\
                &=\left\|\dfrac{b_1^\top T(h_{m})}{b_1^\top T(h_{m})\textbf{1} } - \dfrac{b_1^\top \widetilde{T}(h_{m})}{b_1^\top\widetilde{T}(h_{m})\textbf{1} }\right\|_1 
                    &&\left( \text{def. $b^{b_1}_{h_m}$ and }\widetilde{b}^{b_1}_{h_m} \right)\\
                &\leq\left\|\dfrac{b_1^\top T(h_{m}) - b_1^\top \widetilde{T}(h_{m}) }{ b_1^\top T(h_{m})\textbf{1} }\right\|_1 + \left\|b_1^\top\widetilde{T}(h_{m})\left(\dfrac{1}{b_1^\top T(h_{m})\textbf{1} } - \dfrac{1}{b_1^\top\widetilde{T}(h_{m})\textbf{1} }\right)\right\|_1
                    &&(\text{triangle inequality})\\
                &\leq\left\|\dfrac{b_1^\top T(h_{m}) - b_1^\top \widetilde{T}(h_{m}) }{ b_1^\top T(h_{m})\textbf{1} }\right\|_1 + \left\|b_1^\top\widetilde{T}(h_{m})\right\|_1\left|\dfrac{1}{b_1^\top T(h_{m})\textbf{1} } - \dfrac{1}{b_1^\top\widetilde{T}(h_{m})\textbf{1} }\right|
                    &&(\text{homogeneity of $\|\cdot\|_1$})\\
                &\leq \dfrac{ \left\|b_1^\top T(h_{m}) - b_1^\top \widetilde{T}(h_{m}) \right\|_1 }{ b_1^\top T(h_{m})\textbf{1} }+ b_1^\top\widetilde{T}(h_{m})\textbf{1} \left|\dfrac{1}{b_1^\top T(h_{m})\textbf{1} } - \dfrac{1}{b_1^\top\widetilde{T}(h_{m})\textbf{1} }\right|
                    &&\left(b_1^\top\widetilde{T}(h_m)\geq 0\right)\\
                &\leq \dfrac{ \left\|b_1^\top T(h_{m}) - b_1^\top \widetilde{T}(h_{m}) \right\|_1 }{ b_1^\top T(h_{m})\textbf{1} }+\dfrac{\left|b_1^\top T(h_{m})\textbf{1} -b_1^\top\widetilde{T}(h_{m})\textbf{1}\right|}{b_1^\top T(h_{m})\textbf{1}}
                    &&(\text{simplifying})\\
                &\leq 2\dfrac{ \left\|b_1^\top T(h_{m}) - b_1^\top \widetilde{T}(h_{m}) \right\|_1 }{ b_1^\top T(h_{m})\textbf{1} }
                    &&(|v\textbf{1}|\leq \|v\|_1)\\
                &\le 2|\K| \dfrac{\left\|T(h_{m})-\widetilde{T}(h_{m})\right\|_\infty}{b_1^\top T(h_{m})\textbf{1}} 
                    &&\left( \text{def. $\| \cdot \|_1$} \right)\\
                &\le \dfrac{2|\K|^3 m \delta}{b_1^\top T(h_{m})\textbf{1}} 
                    &&\left( \text{\cref{Equation: Additive bound for primitivity}} \right)\\
                &\leq \dfrac{2|\K|^3 m \delta}{\mu}.
                    &&\left( \text{def. $\mu$} \right)
        \end{align*}   
        Therefore, for $\delta \le \mu \eps / (2|\K|^3 m_\eps)$, we get that, for every $h_m\in \H_m(b_1)$ with $m\le m_\eps$,
        \begin{equation}
            \left\|b^{b_1}_{h_m} - \widetilde{b}^{b_1}_{h_m}\right\|_1
                \le \eps.\label{Equation: difference beliefs same initial and history but perturbed vs unperturbed}
        \end{equation}
        For $m > m_\eps$, by \Cref{Equation: Relate norm and Birkhoff original}, for every $b_1' \in \Delta(\K)$ and $h_{m_\eps}\in \H_{m_\eps}$,
        \begin{align}
            \left\|b^{b_1}_{h_{m_\eps}} - b^{b_1'}_{h_{m_\eps}} \right\|_1
                \le 2\tau_p\left(T(h_{m_\eps})\right). \label{Equation: Relate norm and Birkhoff unperturbed}
        \end{align}
        Because the perturbed system is also primitive, we have that
        \begin{align}
            \left\|\widetilde{b}^{b_1}_{h_{m_\eps}} - \widetilde{b}^{b_1'}_{h_{m_\eps}} \right\|_1
                \le 2\tau_p\left(\widetilde{T}(h_{m_\eps})\right). \label{Equation: Relate norm and Birkhoff perturbed}
        \end{align}
        Because the coefficients of primitivity are close, see \Cref{Equation: Birkhoff coefficient are epsilon close}, we deduce the desired inequality as follows.
        For every $h_m \in \H_m(b_1)$ with  $m > m_\eps$,
        \begin{align*}
            &\left\|b^{b_1}_{h_m}-\widetilde{b}^{b_1}_{h_m}\right\|_1 \\
            &\qquad\le 
                \left\|b^{b_1}_{h_m}-b^{b_1}_{\suffix_{m_\eps}(h_m)}\right\|_1
                +\left\|\widetilde{b}^{b_1}_{h_m}-\widetilde{b}^{b_1}_{\suffix_{m_\eps}(h_m)}\right\|_1
                \\
                &\qquad\qquad
                +\left\|b^{b_1}_{\suffix_{m_\eps}(h_m)}-\widetilde{b}^{b_1}_{\suffix_{m_\eps}(h_m)}\right\|_1
                    &&\text{(triangle inequality)} \\
            &\qquad\le \eps
                +\left\|\widetilde{b}^{b_1}_{h_m}-\widetilde{b}^{b_1}_{\suffix_{m_\eps}(h_m)}\right\|_1+\left\|b^{b_1}_{\suffix_{m_\eps}(h_m)}-\widetilde{b}^{b_1}_{\suffix_{m_\eps}(h_m)}\right\|_1
                    &&\text{(ABR)} \\
            &\qquad\le 2 \eps + \left\|\widetilde{b}^{b_1}_{h_m}-\widetilde{b}^{b_1}_{\suffix_{m_\eps}(h_m)}\right\|_1
                &&\text{(\cref{Equation: difference beliefs same initial and history but perturbed vs unperturbed})} \\
            &\qquad\le 2\eps+\left\|\widetilde{b}^{\overline{b}}_{\suffix_{m_\eps}(h_m)}-\widetilde{b}^{b_1}_{\suffix_{m_\eps}(h_m)}\right\|_1
                &&\text{(def. $\overline{b}$)} \\
            &\qquad\le 2\eps+2\tau_p\left(\widetilde{T}(\suffix_{m_\eps}(h_m))\right)
                &&\text{(\cref{Equation: Relate norm and Birkhoff perturbed})} \\
            &\qquad\le 3\eps+2\left|\tau_p(T(\suffix_{m_\eps}(h_m)))-\tau_p(\widetilde{T}(\suffix_{m_\eps}(h_m)))\right|
                &&\text{(triangle inequality)} \\
            &\qquad\le 4\eps,
                &&\text{(\cref{Equation: Birkhoff coefficient are epsilon close})}
        \end{align*}
        where $\overline{b}$ is the belief obtained from $b_1$ after playing the first $(m-m_\eps)$ stages of $h_m$ under $\widetilde{p}$.
        At the end, we obtain the result by choosing $\delta < \min \left\{ \dfrac{\rho}{|\K|^2m_\eps} \dfrac{e^{ \eps} - 1}{e^{ \eps} + 1} , \dfrac{\mu \eps}{2|\K|^3 m_\eps}\right\}$.
\end{proof}

\noindent Finally, we prove \Cref{Theorem: Verifying Primitive and Ergodic is PSPACE}, i.e., checking ergodicity or primitivity is in PSPACE.

\begin{proof}[Proof of \Cref{Theorem: Verifying Primitive and Ergodic is PSPACE}]

    Consider an MPOSG $\Gamma$ and $m\in \NN^*$.
    Because $\H_m$ is finite, we define the worst-case coefficients $\rho_e(m)\coloneqq \max_{h_m\in \H_m}\tau_e\left(T(h_m)\right)$ and $\rho_p(m)\coloneqq \max_{h_m\in \H_m}\tau_p\left(T(h_m)\right)$ and
    \begin{equation*}
        n_e\coloneqq \dfrac{3^{|\K|}-2^{|\K|+1}+1}{2}
        \qquad\text{and}\qquad
        n_p\coloneqq 2^{|\K|}-2 .
    \end{equation*}
    By~\cite{paz1971introduction}, we have that $\Gamma$ is blind ergodic if and only if $\rho_e(m)<1$ for some $m\le n_e+1$.
    By~\cite{cohen1982sets}, we have that $\Gamma$ is primitive if and only if $\rho_p(m)<1$ for some $m\le n_p+1$.

    \smallskip\noindent\emph{Support conditions.}
        By~\cite{paz1971introduction}, we have that, for every stochastic matrix $P$,
        \begin{equation}
            \tau_e(P) = 1-\min_{k,\overline{k}\in \K}\sum_{k'\in \K}\min\left\{P_{k,k'},P_{\overline{k},k'}\right\},
            \label{Equation: Coefficient of ergodicity via minima}
        \end{equation}
        so that $\tau_e(P)<1$ if and only if $P$ is scrambling.
        Moreover, we get that $\tau_p(P)<1$ if and only if all coordinates of $P$ are strictly positive.
        Therefore, both criteria depend on a matrix only through the position of its zero coordinates.
        Accordingly, given a nonnegative matrix $P$, we define its \emph{support matrix} $C(P)\in \{0,1\}^{|\K|\times |\K|}$ by, for every $k,k'\in \K$,
        \begin{equation*}
            C(P)_{k,k'}\coloneqq
            \begin{cases}
                1 & \text{if } P_{k,k'} > 0, \\
                0 & \text{if } P_{k,k'} = 0.
            \end{cases}
        \end{equation*}
        Given $U,V\in \{0,1\}^{|\K|\times |\K|}$, we define the Boolean matrix multiplication by
        \begin{equation*}
            \left(U\odot V\right)_{k,k'}\coloneqq \bigvee_{j\in \K}\left(U_{k,j}\wedge V_{j,k'}\right).
        \end{equation*}

    \smallskip\noindent\emph{Polynomial space algorithm.}
        Fix $m\in[1\until n_e+1]$ (resp., $m\in[1\until n_p+1]$).
        By the characterization of ergodic MBSGs (resp., primitive MPOSGs), we have to decide whether $\rho_e(m)<1$ (resp., $\rho_p(m)<1$).
        Each of these two conditions must hold for every history of length $m$.
        Instead, we study their negations, which only involve one history of length $m$.
        Namely, we decide whether $\rho_e(m)=1$ (resp., $\rho_p(m)=1$), that is, whether there exists a history $h_m\in \H_m$ such that $C\left(T(h_m)\right)$ has two rows with disjoint supports (resp., a zero coordinate).

        Both problems can be decided by the following nondeterministic algorithm.
        Initially, the algorithm stores the identity matrix $U\in \{0,1\}^{|\K|\times |\K|}$ and a counter equal to zero.
        Then, at each of the $m-1$ iterations, it chooses an action-signal pair $(a,s)\in \A\times \S$, replaces $U$ by $U\odot C\left(P(a,s)\right)$, and increments the counter.
        Finally, it accepts if and only if the resulting matrix $U$ has two rows with disjoint supports (resp., a zero coordinate).
        The $m-1$ action profile and signal pairs chosen by the algorithm form a history $h_m\in \H_m$.
        Consider nonnegative matrices $P,P'\in \RR^{|\K|\times |\K|}$.
        We have that, for every $k,k'\in\K$, $(PP')_{k,k'}=\sum_{j\in \K}P_{k,j}P'_{j,k'}$ is strictly positive if and only if there exists $j\in \K$ such that $P_{k,j}>0$ and $P'_{j,k'}>0$.
        Therefore, we get $C(PP')=C(P)\odot C(P')$.
        By induction, we get that the resulting matrix $U$ is equal to $C\left(T(h_m)\right)$.
        By definition, a nondeterministic algorithm accepts if and only if at least one its runs accepts. 
        Therefore, the algorithm accepts if and only if there exists a history $h_m\in \H_m$ such that $C\left(T(h_m)\right)$ has two rows with disjoint supports (resp., a zero coordinate).
        The matrix $U$ requires space $\mathcal{O}\left(|\K|^2\right)$, while the counter, which is bounded by $m-1\le 3^{|\K|}$, requires space $\mathcal{O}(|\K|)$ in binary.
        We deduce that deciding whether $\rho_e(m)=1$ (resp., $\rho_p(m)=1$) belongs to \textnormal{NPSPACE}.

        By Savitch's theorem~\cite{savitch1970relationships}, we have that $\textnormal{NPSPACE}=\textnormal{PSPACE}$.
        Because $\textnormal{PSPACE}$ is closed under complementation, deciding whether $\rho_e(m)<1$ (resp., $\rho_p(m)<1$) for a fixed $m$ also belongs to \textnormal{PSPACE}.
        It remains to decide whether there exists $m\in[1\until n_e+1]$ (resp., $m\in[1\until n_p+1]$) such that $\rho_e(m)<1$ (resp., $\rho_p(m)<1$).
        To do so, we run the deterministic procedure obtained above successively for every such $m$, and we accept if and only if one of these runs accepts.
        Because these runs reuse the same space and the current $m$ requires space $\mathcal{O}(|\K|)$ in binary, we conclude that verifying either the ergodicity or the primitivity condition can be done in \textnormal{PSPACE}.
\end{proof}

\end{document}